\documentclass[superscriptaddress,nofootinbib,tightenlines,preprint]{revtex4-2}
\pdfoutput=1
\usepackage[utf8]{inputenc}

\usepackage[pdftex,breaklinks,colorlinks,linktocpage,
citecolor=blue,
urlcolor=blue, linkcolor=blue]{hyperref}

\makeatletter
\renewcommand{\p@subsection}{}
\makeatother

\usepackage{bm}
\usepackage{amssymb}
\usepackage{amsfonts}
\usepackage{mathrsfs}
\usepackage{amsmath}
\usepackage{amsthm}

\usepackage{bbold}
\usepackage{braket}
\usepackage{physics}
\usepackage{graphicx}
\usepackage{cleveref}
\usepackage{colonequals}

\Crefname{section}{Sec.}{Secs.}
\Crefname{equation}{Eq.}{Eqs.}

\newcommand{\be}{\begin{equation}}
\newcommand{\ee}{\end{equation}}
\newcommand{\bea}{\begin{eqnarray}}
\newcommand{\eea}{\end{eqnarray}}

\def\bml{\begin{subequations}}
\def\blea{\bml\begin{eqnarray}}
\def\eml{\end{subequations}}
\def\elea{\end{eqnarray}\eml}

\theoremstyle{plain}
\numberwithin{equation}{section}
\newtheorem{theorem}{Theorem}[section]
\newtheorem{corollary}[theorem]{Corollary}
\newtheorem{lemma}[theorem]{Lemma}
\newtheorem{prop}[theorem]{Proposition}
\newtheorem{remark}[theorem]{Remark}
\newtheorem{definition}[theorem]{Definition}
\newtheorem{conjecture}[theorem]{Conjecture}

\newcommand{\nord}[1]{{:}#1{:}}

\newcommand{\x}{\mathbf{x}}

\DeclareMathOperator{\R}{\mathbb{R}}

\DeclareMathOperator \supp {supp}
\def \RR {\mathbb{R}}
\def \loc {\mathrm{loc}}
\def \madm {m_{\mathrm{ADM}}}

\date{\today}

\begin{document}

\title{Positive energy theorem with weakened energy conditions and applications in semiclassical gravity}

\author{Eduardo Hafemann}
\thanks{\href{mailto:eduardo.hafemann@uni-hamburg.de}{eduardo.hafemann@uni-hamburg.de}}
\affiliation{Fachbereich Mathematik, Universit{\"a}t Hamburg, Bundesstra{\ss}e 55, 20146 Hamburg, Germany}
\affiliation{Dipartimento di Matematica ``Tullio Levi-Civita'', Universit{\`a} di Padova, via Trieste 63, 35121 Padova (PD), Italy}

\author{Eleni-Alexandra Kontou}
\email{eleni.kontou@kcl.ac.uk}
\affiliation{Department of Mathematics, King’s College London, Strand, London WC2R 2LS, UK}

\author{Joshua A Procter}
\email{joshua.procter@kcl.ac.uk}
\affiliation{Department of Mathematics, King’s College London, Strand, London WC2R 2LS, UK}

\begin{abstract}
The positive energy theorem states that the total Arnowitt–Deser–Misner (ADM) energy of an asymptotically flat initial data set is non-negative, traditionally assuming that the initial data set or the underlying spacetime satisfies the pointwise dominant energy condition (DEC). Pointwise energy conditions are, however, known to be violated by classical non-minimally coupled fields as well as by quantum fields in the context of semiclassical gravity. In this work, we establish a generalization of the positive energy theorem for $n$-dimensional asymptotically flat spin initial data sets by replacing the pointwise DEC with an averaged energy inequality that is inspired by quantum energy inequalities (QEIs) and is satisfied by some fields that violate the pointwise DEC. Adapting Witten’s spinorial approach, we prove the positivity of the ADM energy-momentum, after showing that the associated Dirac–Witten operator remains an isomorphism under this weakened energy condition. We then demonstrate the applicability of the framework by deriving the required averaged inequality for the classical non-minimally coupled scalar field, in both the time-symmetric and non-time-symmetric settings, and for a minimally coupled quantum scalar field satisfying a quantum energy inequality. These examples show that the theorem applies in physically relevant settings where the classical pointwise DEC fails, including those arising in the context of semiclassical gravity.
\newline \newline
\textbf{Keywords.} Positive energy theorem, weakened energy conditions, quantum energy inequalities, semiclassical gravity, non-minimally coupled scalar fields
\end{abstract}

\maketitle

\newpage

\tableofcontents

\newpage

\section{Introduction}
\label{sec:introduction}

While in ordinary field theories the local energy density is described by a well-defined stress–energy tensor, the situation is considerably more subtle in general relativity. Because gravity is encoded in the geometry of spacetime itself, there is no generally accepted notion of a local gravitational energy-momentum tensor. In particular, the equivalence principle implies that along any timelike worldline one can always choose a locally inertial coordinate system in which the gravitational field vanishes at a point. Any local expression for the gravitational energy density would therefore also vanish there, illustrating the difficulty of assigning a coordinate-independent local energy density to the gravitational field (see e.g. $\S$20.4 \cite{Misner:1973prb}).

Although a local notion of gravitational energy is absent, global notions of energy can nevertheless be defined for suitable classes of spacetimes. In asymptotically flat spacetimes, for example, the total energy of an isolated gravitating system is characterized by the Arnowitt-Deser-Misner (ADM) energy, or the ADM mass, which is defined from the asymptotic behavior of the gravitational field at spatial infinity \cite{Arnowitt:1960es}. A fundamental question is whether this energy is necessarily non-negative for reasonable matter. Positivity is closely related to the stability of Minkowski spacetime, which should represent the unique zero-energy configuration and thus the ground state of the theory.

The positivity of gravitational energy was first established in a number of special cases. For spherically symmetric initial data a proof was given by Leibovitz and Israel \cite{Leibovitz:1970ar}. O'Murchadha and York \cite{OMurchadha:1974pq} subsequently analyzed time-symmetric initial data and maximal hypersurfaces, while Jang \cite{jang1976positive} proved positivity for spacetimes admitting a flat initial hypersurface.

The first general proof of the positive energy theorem was obtained by Schoen and Yau \cite{Schoen:1979rg}, using techniques from differential geometry and geometric analysis. A few years later, Witten \cite{Witten1981} provided an alternative proof based on spinorial methods, which is both conceptually elegant and technically simpler.

A common feature of both proofs is the assumption of the dominant energy condition (DEC). In its physical form \cite{Kontou:2020bta}, the DEC states that
\be
T_{\mu \nu}t^\mu \xi^\nu \geq 0 \,,
\ee
where $t^\mu$ and $\xi^\mu$ are co-oriented timelike vectors. Equivalently, the DEC may be expressed geometrically in terms of the Einstein tensor through Einstein's equations: $G_{\mu \nu} t^\mu \xi^\nu \geq 0$. Another equivalent formulation states that the local energy density measured by any timelike observer is non-negative and that the energy–momentum flux vector is future-directed and causal. Physically, the DEC requires that energy and momentum propagate within the local light cone. This is often interpreted as excluding superluminal transport of energy, although a well-posed initial value formulation arguably provides a more fundamental characterization of causality \cite{Earman:2014nra}. 

Pointwise energy conditions such as the DEC are, however, known to be violated by some classical fields \cite{Barcelo:1999hq,Fliss:2023rzi} and in general in quantum field theory \cite{Epstein:1965zza}. Consequently, any extension of the positive energy theorem to DEC violating fields and in particular to semiclassical gravity requires a suitable replacement for the classical energy conditions. One important class of such constraints is provided by quantum energy inequalities (QEIs), which bound the magnitude and duration of negative energy densities averaged along timelike curves or over spacetime regions. First introduced by Ford \cite{Ford:1978qya}, QEIs have since been established for a wide variety of free quantum fields (see \cite{Kontou:2020bta} for references within). A QEI integrated over a spacetime region often takes the form 
\begin{equation}\label{eq:general_QEI}
    \int\langle\nord{\rho}\rangle F(x)^2dvol_g\ge -|||F||| \,,
\end{equation}
where $|||F|||=\sum_i c_i \|F^{(i)}\|^2_{L^2}$ is a Sobolev norm, the $c_i$'s are non negative constants and $F$ is a smooth compactly supported, real valued function. The expression $\langle\nord{\rho}\rangle$ is the expectation value of the renormalized energy density in the context of quantum field theory. 

These developments suggest that averaged, rather than pointwise, energy conditions may provide the appropriate framework for extending classical gravitational theorems into the quantum regime. Conditions involving integrals of the quantities appearing in the DEC over compact regions are, at least in principle, compatible with the constraints imposed by quantum field theory. Similar ideas have already been successfully employed in generalizations of the singularity theorems \cite{Fewster:2019bjg, Freivogel:2020hiz, Fewster:2021mmz}, Hawking's area theorem \cite{Kontou:2023ntd}, and, more recently, the Penrose inequality \cite{Hafemann:2025mjf}.

For this result to be applicable to quantum fields, we need to use the semiclassical Einstein equation
\be
\label{eqn:SEE}
R_{\mu\nu} - \frac{1}{2} R \,g_{\mu\nu} = \kappa \langle T_{\mu\nu} \rangle_\omega \,,
\ee
where $\langle T_{\mu\nu} \rangle_\omega$ is the expectation value of the stress-energy tensor on a class of states $\omega$. A solution to this equation consists of a set $(g_{\mu \nu},\omega)$ of the spacetime metric and the quantum state. In this line of work, we are not proving the existence of solutions to Eq.~\eqref{eqn:SEE} but assuming a solution exists to connect the lower bounds on expectation values to geometric quantities. In that sense this work lies in the realm of \textit{semiclassical gravity}: quantum fields self-consistently generating a classical curved background. 

The condition we suggest in this work is
\begin{equation}
\label{eqn:condition}
  \int_{\Sigma}(\rho-|J|) f^2 d\mu_h \geq -C_0\|f\|_{L^2_{\delta}}^2 -C_1\| df\|^2_{L^2_{\delta-1}} \text{ for all } f \in C^\infty_c(\Sigma),
\end{equation}
where $\rho$ and $J$ are the energy density and the momentum-vector, respectively, induced by the initial data associated to a spacelike hypersurface $\Sigma$, and $C_0$, $C_1$ are non-negative coefficients. We note the space of functions that the bound is on $\| \cdot \|_{L^2_{\delta}}^2$ where $\delta>0$. This is not how normally an averaged energy condition or QEI is structured so this extra decay needs to be embedded in the derivation. In principle, the weight adds a bound on the amount of negative energy that the system is picking up. We address that issue in \Cref{Classical Fields} and \ref{Quantum Fields}.

Another problematic aspect of the condition of Eq.~\eqref{eqn:condition} is that it is integrated over a compactly supported spatial region. As shown in Ref.~\cite{Fewster:2002ne}, quantum energy inequalities integrated over a compactly supported spatial average generally possess divergent lower bounds.  Consequently, within our approach, the averaging procedure must incorporate a temporal component, so that the bound in \Cref{eqn:condition} is obtained through an appropriate integration in the time direction using \Cref{eq:general_QEI}. This is discussed in detail in \Cref{Quantum Fields}.

\newpage
Here we present two main results:
\begin{enumerate}
    \item
Proving the positive energy theorem with a condition of the form Eq.~\eqref{eqn:condition} using Witten’s method \cite{Witten1981}.
\item
Giving examples of deriving such a condition for classical and quantum fields.
\end{enumerate}

The paper is organized as follows. We begin in \Cref{sec:preliminaries} by discussing the preliminaries of our construction, in particular the initial data sets, the ADM mass and spinors. In \Cref{sec:theorem} we state our main theorem which we proceed to prove. In \Cref{Classical Fields} we derive our condition for the case of non-minimally coupled scalar fields that violate the DEC for time-symmetric and non-time-symmetric initial data. In \Cref{Quantum Fields} we derive our condition for the minimally coupled scalar quantum field. We conclude in \Cref{sec:discussion} with a summary and future directions.  

\section{Preliminaries}\label{sec:preliminaries}

This section is devoted to introducing notation, definitions, and relevant background results for this work.

\subsection{Initial data set and ADM mass}\label{sec:InitialDataADMmass}
A spacetime is a pair $(M^{n+1}, g)$, where $M^{n+1}$ is a $n+1$-dimensional, $n\geq 3$, manifold endowed with a Lorentzian metric $g$. Given a symmetric $(0, 2)$-tensor $T$, called the \textit{stress-energy tensor}, a spacetime is said to satisfy the Einstein equation if
\begin{equation}
    G_{\mu\nu} \colonequals R_{\mu\nu}-\frac{1}{2} R g_{\mu\nu}= \kappa T_{\mu\nu},
    \label{Einstein Equation}
\end{equation}
where $G_{\mu \nu}$ is the spacetime Einstein tensor, $R_{\mu \nu}$ and $R$ denote the Ricci and scalar curvatures of the Lorentzian metric $g$, and $\kappa$ is a proportionality constant of the Einstein equations in $n+1$-dimensions. We say that $(M^{n+1}, g)$ satisfies the \textit{Dominant Energy Condition} (DEC) if $T_{\mu\nu} t^\mu \xi^\nu \geq 0 $ for all future-pointing causal vectors $t^\mu, \xi^\nu$.

Let $(\Sigma^n, h, \mathcal{K})$ be a spacelike hypersurface on $(M^{n+1},g)$ with the induced Riemannian metric $h$ on $\Sigma^n$ and $\mathcal{K}$ is the second fundamental form of $\Sigma^n$ associated with the future-directed unit normal vector $n$. The energy density $\rho = \frac{1}{\kappa}{G_{\mu\nu}}{n}^\mu{n}^\nu$ and the spacelike energy-momentum vector, i.e., the projection of $\frac{1}{\kappa} G^{\mu\nu} n_\nu$ given by $J^\mu = \frac{1}{\kappa} h^\mu_\alpha G^{\alpha\nu} n_\nu$, can be expressed in terms of $(\Sigma^n, h, \mathcal{K})$ via the Gauss-Codazzi equations and Einstein equation as 
\begin{equation}
    \rho =\frac{1}{2 \kappa}\bigg(\tilde{R}  +(\tr_h \mathcal{K})^2-|\mathcal{K}|^2\bigg) \,,
    \label{Energy Density}
\end{equation}
and
\begin{equation}
    J  = \frac{1}{\kappa}\operatorname{div}_h (\mathcal{K}-(\tr_h \mathcal{K})h) \,,
    \label{Momentum Density}
\end{equation}
where $\tilde{R}$ is the scalar curvature of $\Sigma$ and $\mathcal{K}_{ij}$ is the extrinsic curvature of $\Sigma$. If $(M^{n+1}, g)$ satisfy the DEC, then $\rho \geq |J|$ on $\Sigma$.

In particular, both $\rho$ and $J$ depend only on the triplet $(\Sigma, h, \mathcal{K})$ and not on the ambient spacetime. This motivates the following abstract definition: we call a triplet $(\Sigma, h, \mathcal{K})$, where $(\Sigma, h)$ is a Riemannian manifold and $\mathcal{K}$ is a symmetric $(0,2)$-tensor, an \textit{initial data set}. Given such a triplet, we define $\rho$ and $J$ by the right-hand sides of Eq.~\eqref{Energy Density} and Eq.~\eqref{Momentum Density}. We say that an initial data set $(\Sigma, h, \mathcal{K})$ satisfies the DEC if $\rho \geq |J|$.

\begin{definition}\label{def:asymp_flat}
    An initial data set $(\Sigma^n, h, \mathcal{K})$ is \textit{asymptotically flat} if there exists a compact set $\Omega$ and a smooth diffeomorphism
\begin{equation}
\Phi \colon \Sigma \setminus \Omega \to \RR^n\setminus \overline{B}_{R}(0),
\end{equation}
where $\overline{B}_R(0)$ denotes a Euclidean closed ball of radius $R\geq1$, and in that coordinate chart $x^i$ we have
\begin{align}
    h_{ij}(x) & = \delta_{ij} + O_2(|x|^{-\tau})\\
    \mathcal{K}_{ij}(x) & = O_1(|x|^{-\tau-1}) \label{eq:decayK}
\end{align}
for some $\tau> (n-2)/2$. Here, $O_k(|x|^{-\tau})$ denotes an unspecified function $f$ such that 
$$ |f(x)|+ |x| |\partial_1f(x)|+ \ldots + |x|^k |\partial_k f(x)| \leq C |x|^{-\tau}.$$ Moreover, we also assume that $\rho$ and $J$ are integrable. In particular, if $\mathcal{K} \equiv 0$, we say that $(\Sigma, h)$ is an asymptotically flat manifold.
\end{definition}

Let $(\Sigma, h, \mathcal{K})$ be an asymptotically flat initial data set, the \textit{ADM energy-momentum} $(E, P)$ is well-defined \cite{Bartnik, Chrusciel1986} and is given by 
\be
E:= \lim_{r\rightarrow \infty} \frac{1}{2(n-1)\omega_{n-1}} \int_{S_r} \sum_{i,j=1}^{n} (\partial_i h_{ij} - \partial_jh_{ii}) {\nu}^j dS^0 \,,
\ee
and
\be
P_i:= \lim_{r\rightarrow \infty} \frac{1}{(n-1)\omega_{n-1}} \int_{S_r} \sum_{j=1}^n(\mathcal{K}_{ij} - (\operatorname{tr}_h \mathcal{K})h_{ij}) {\nu}^j dS^0 \,.
\ee
Here, $S_r$ is the coordinate sphere of radius $r$, $\nu$ is its outward unit normal, $dS^0$ is the Euclidean area element of $S_r$, and $\omega_{n-1}$ is the area of the standard unit $(n-1)$ sphere. If the ADM energy-momentum satisfies $E \geq |P|$, the ADM mass of an asymptotically flat initial data set is defined to be
\be
\madm = \sqrt{E^2 - |P|^2} \,.
\ee

Here, we also introduce weighted Sobolev spaces for asymptotically flat manifolds. These spaces serve as the natural analogue of asymptotically flat manifolds with pointwise decay conditions.

\begin{definition}
\label{def:WeightedNormDef}
Let $(\Sigma^n, h)$ be an asymptotically flat manifold. Let $r$ be a smooth positive function on $\Sigma$ such that $r=1$ on $\Omega$, and $r(x)=|x|$ outside a larger compact set $\Omega^\prime$. For every $k\in \mathbb{N}$, $p\ge 1$, and $s\in \RR$, we define the \textit{weighted Sobolev space} $W^{k,p}_s(\Sigma)$ to be the space of functions $u\in W^{k,p}_\loc(\Sigma)$ with finite norm
\be
\|u\|_{W^{k,p}_s(\Sigma)}^p=\sum_{i=0}^k \| \tilde{\nabla}^i u\|^p_{L^p_{s-i}(\Sigma)}\,,
\ee
where $\tilde{\nabla}$ denotes the Levi-Civita connection associated with $h$ and the weighted $L^p_s$ norm is defined by 
\be
\|u\|_{L^p_s(\Sigma)}=\left(\int_{\Sigma} |u|^p r^{-sp-n} \, d\mu_h \right)^\frac 1p \,,
\ee
if $p<\infty$, while for $p=\infty$ we define $\|u\|_{L^\infty_s(\Sigma)} = \|r^{-s}u\|_{L^\infty(\Sigma)}$.
\end{definition}

Similarly as in Euclidean space, complete asymptotically flat manifolds $(\Sigma^n, h)$ admit Poincaré-type inequalities that bound a function by its derivatives and the underlying geometry. In particular, for any $p\geq1$ and $s<0$, there exists a constant $C>0$, depending on $p$, $s$, and the geometry of $(\Sigma^n, h)$, such that for all $u \in W^{1,p}_{s}$,
\begin{equation}\label{eq:PoincareConstantMfd}
\|u\|_{L^p_{s}}^p \leq C \| \tilde{\nabla} u\|_{L^p_{s-1}}^p,
\end{equation}
where $\tilde{\nabla}$ denotes the induced Levi-Civita connection associated with $h$. For the case $p=2$ and decay rate $q=(n-2)/2$, we define the \textit{Poincaré constant} $C_P$ as the \textit{smallest constant} such that
\begin{equation}\label{eq:PoincareConstantMfdmin}
\|u\|_{L^2_{-q}} \leq C_P \| \tilde{\nabla} u\|_{L^2_{-q-1}},
\end{equation}
for all  $u \in W^{1,2}_{-q}$. In particular, note that $L^2 = L^2_{-q-1}$ for this choice of $q$. From here, we shall use a tilde notation, such as $\tilde \nabla$, to denote hypersurface intrinsic objects to $\Sigma$, and non-tilde notation, such as $\nabla$, to denote objects derived from the spacetime $M$.

\subsection{Spinors}\label{section:spinors}

In what follows, we introduce spinors and state some standard results in the literature. A standard reference for spin geometry is \cite{LawsonMichelsohn1989}, while we follow the presentation of \cite{ParkerTaubes1982,GeometricRelativity}. Let $(\Sigma, h, \mathcal{K})$ be an initial data set and assume $\Sigma^n$ is a smooth \emph{spin} manifold with a fixed spin structure. Denote by $\tilde S(\Sigma)$ the intrinsic spinor bundle induced by $(\Sigma, h)$ with associated Clifford bundle $\mathrm{Cl}(T\Sigma)$ and its Clifford multiplication $\cdot: \mathrm{Cl}(T\Sigma) \otimes \tilde S(\Sigma) \to \tilde S(\Sigma)$. The spinor bundle is equipped with a Hermitian positive definite inner product $\langle \cdot , \cdot \rangle,$ with the properties
\begin{equation}
\langle v \cdot \psi, v \cdot \phi \rangle = |v|^2 \langle \psi, \phi \rangle, \quad\quad \langle v \cdot \psi, \phi\rangle = - \langle \psi, v \cdot \phi \rangle,
\end{equation}
for every $p \in \Sigma$, $v \in T_p\Sigma$ and $\phi, \psi \in \tilde S_p(\Sigma)$. We define the pointwise norm by
\begin{equation}
    |\psi|^2 := \langle \psi , \psi \rangle .
\end{equation}
If $e_1,\ldots,e_n$ is an oriented local orthonormal frame, then it lifts to a local orthonormal spinor frame $\psi_1, \ldots, \psi_N$ of the spinor bundle with $N=2^{\lfloor{n/2}\rfloor}$, where $\lfloor \cdot \rfloor$ is the floor operator. These spinors are referred to as \emph{constant spinors} with respect to the given frame. 

Fix a local orthonormal frame $e_1,\ldots,e_n$. The Levi-Civita connection of $(\Sigma, h)$ induces a connection $\tilde \nabla$ on $\tilde S(\Sigma)$ that acts on constant spinors $\psi_I$ with respect to this frame by
\begin{equation}\label{eq:connection_spinors}
   \tilde \nabla_i \psi_I =  \frac{1}{4} \sum_{k,l=1}^n\omega_{k l}(e_i) e_k  e_l \cdot \psi_I,
\end{equation}
where $\omega$ is the connection one form with respect to $e_1,\ldots, e_n$ and $I=1,2 \dots, N$. The spin connection $\tilde \nabla$ is compatible with the Hermitian product, that is 
\begin{equation}
    \langle \tilde \nabla \psi, \phi \rangle + \langle \psi, \tilde \nabla \phi \rangle = d \langle \psi, \phi \rangle,
\end{equation}
for any spinors $\psi, \phi \in C^\infty(\tilde S( \Sigma))$. The connection also respects the module structure of $\tilde S(\Sigma)$ over $\mathrm{Cl}(T\Sigma)$, more precisely,
\begin{equation}
    \tilde \nabla (v \cdot \psi) = (\tilde \nabla v) \cdot \psi + v \cdot (\tilde \nabla\psi),
\end{equation}
for any $v \in C^\infty(T\Sigma)$ and $\psi \in C^\infty( \tilde S(\Sigma))$.

From this, we define the hypersurface intrinsic Dirac-Witten operator, $\tilde{\mathscr{D}}$, as
\begin{equation}
    \tilde{\mathscr{D}}\psi=e_i\cdot\tilde\nabla_i\psi,
\end{equation}
where $e_1,\ldots, e_n$ is a local orthonormal frame and $\psi \in C^\infty( \tilde S(\Sigma))$.

Define the spacetime spinor bundle by  $S(\Sigma)\colonequals \tilde S(\Sigma) \oplus \tilde S(\Sigma)$ with the inner product induced by $\langle \cdot, \cdot \rangle$. In what follows, we introduce a Clifford bundle that acts on $S(\Sigma)$. Let $\R  \times T\Sigma$ be a bundle and denote by $e_0$ the $(1,0)$ section. Define the Clifford bundle $\mathrm{Cl}(\R \times T\Sigma)$ generated by the relation $e_\mu e_\nu + e_\nu e_\mu = -2 \eta_{\mu \nu}$, where $\mu,\nu=0,\ldots,n$ and $e_1,\ldots,e_n$ is any orthonormal basis of any $T_p\Sigma$. This Clifford bundle acts on $S(\Sigma)$ via
\begin{equation}
 v \cdot (\psi_1, \psi_2) = (v \cdot \psi_1, -v \cdot \psi_2), \quad \quad e_0 \cdot (\psi_1, \psi_2) = (\psi_2, \psi_1), 
\end{equation}
for any spinors $\psi_1, \psi_2 \in \tilde S_p(\Sigma)$, and any vector $v \in T_p\Sigma$. The spinor connection $\tilde \nabla$ on $\tilde S(\Sigma)$ induces a connection on $S(\Sigma)$ that commutes with the action of $e_0$. Instead of this induced connection, we introduce a new connection $\nabla$ on $S(\Sigma)$ acting on a spinor $\psi \in C^\infty(S(\Sigma))$ by
\begin{equation}
\label{eqn:conhyper}
    \nabla_i\psi = \tilde\nabla_i\psi +\frac{1}{2}\mathcal{K}_{ij}e_j e_0\cdot\psi,
\end{equation}
where $\mathcal{K}_{ij}$ is the second fundamental form of $\Sigma$. We may also note that $\nabla_i$ and $\tilde \nabla_i$, agree when $\Sigma$ is time symmetric and thus $\mathcal{K}_{ij}=0$. If the initial data set is sitting in a spacetime, $\nabla_i$ is the Levi-Civita connection coming from spacetime, while $\tilde \nabla$ is the Levi-Civita connection induced by the hypersurface metric. Moreover, the connection $\nabla$ does not preserve the positive definite Hermitian product, whereas $\tilde \nabla$ does.

From this, we can define the spacetime Dirac-Witten operator $\mathscr D$ by
\begin{equation}\label{eqn:diracoperator}
    \mathscr D \psi  := e_i\cdot \nabla_i \psi = \tilde{\mathscr{D}}\psi +\frac{1}{2}\mathcal{K}_{ij}e_i e_j e_0\cdot\psi=\tilde{\mathscr{D}}\psi-\frac{1}{2}\tr_h(\mathcal{K})e_0 \cdot\psi.
\end{equation}
Now we can introduce the Dirac equation
\be
\mathscr D \psi=0 \,.
\ee
Spinors $\psi$ that obey the Dirac equation are called \textit{Harmonic Spinors}. In particular, spinors satisfying $\nabla \psi=0$ are harmonic, such spinors are called \textit{$\nabla$-parallel spinors}.

Then, we have the following Schr\"odinger-Lichnerowicz formulas for initial data sets (see Theorems $8.21$ and $5.10$ in \cite{GeometricRelativity}).

\begin{theorem}\label{Schrodinger-Lichnerowicz Formula}
    Let $(\Sigma,h,\mathcal{K})$ be a spin initial data set. For any spinors $\psi\in C^\infty(S(\Sigma))$, we have
    \begin{equation}
    \label{eqn:Schrodinger-Lichnerowicz Formula}
        \mathscr{D}^2\psi = \nabla^*\nabla\psi + \frac{\kappa}{2}(\rho+Je_0)\psi,
    \end{equation}
    where $\nabla^*$ is the formal adjoint of the operator $\nabla$.
\end{theorem}

 The proofs of Eqs.~\eqref{eqn:diracoperator} and \eqref{eqn:Schrodinger-Lichnerowicz Formula} can be found in \cite{GeometricRelativity} and are independent of any energy conditions used.
 
 In order to present the main mechanism needed to prove the spacetime positive mass theorem, we need to introduce weighted Sobolev spaces and constant spinors at infinity. Assume that $(\Sigma, h, \mathcal{K})$ is an asymptotically flat initial data. The weighted $W^{1,2}_{s}$ Sobolev norm of a spinor $\psi$ is defined by
\begin{equation}
\|\psi\|_{W^{1,2}_{s}}^2 = \int_\Sigma |\psi|^2 \, r^{-2s-n} d\mu_h +  \int_\Sigma | \tilde{\nabla} \psi|^2 r^{-2s-n+2} d\mu_h \,,
\end{equation}
where $|\psi|$ is the pointwise norm induced by the Hermitian positive definite inner product and $| \tilde{\nabla} \psi|^2 = h^{ij} \langle \tilde{\nabla}_i \psi, \tilde{\nabla}_j \psi\rangle$. We say that $\psi \in W^{1,2}_{s}$ if this norm is finite.

Let $e_1,\ldots, e_n$ be an $h$-orthonormal frame obtained by applying the Gram-Schmidt process to the standard basis $\partial_1,\ldots, \partial_n$ associated with the asymptotically flat coordinates. This construction yields $e_i - \partial_i \in W^{1,2}_{-q}$ in the asymptotically flat end, where $q=(n-2)/2$. As before, we can lift this frame to a local orthonormal basis of the spinor bundle. Spinors with constant components in this frame are called \textit{constant spinors at infinity}. With this notation, we present the following result (see \cite[Corollary 8.26]{GeometricRelativity,GeometricRelativityErratum}).

\begin{corollary}\label{cor:SpinorsEnergy}
    Let $(\Sigma^n, h, \mathcal{K})$ be an n-dimensional asymptotically flat spin initial data set, where $n\geq3$, and let $q=\frac{n-2}{2}$. Let $\psi_0$ be a constant spinor at infinity, as constructed above. Then, for any $\psi \in C^\infty(S(\Sigma))$ satisfying $\psi - \psi_0 \in W^{1,2}_{-q}$, we have
    \begin{equation}
        \int_\Sigma \bigg(|\nabla\psi|^2-|{\mathscr D}\psi|^2+\frac{\kappa}{2}\langle \psi,  (\rho+Je_0)\cdot \psi \rangle \bigg)d\mu_h =\frac{1}{2}(n-1)\omega_{n-1}(|\psi_0|^2 E-\langle \psi_0,P_j e_j e_0 \psi_0 \rangle)\,,
    \end{equation}
    In particular, there exists a constant spinor $\psi_0$ such that, for any $\psi \in C^\infty(S(\Sigma))$ satisfying $\psi - \psi_0 \in W^{1,2}_{-q}$, we have   
    \begin{equation}
        \int_\Sigma \bigg(|\nabla\psi|^2-|{\mathscr D}\psi|^2+\frac{\kappa}{2}\langle \psi,  (\rho+Je_0)\cdot \psi \rangle \bigg)d\mu_h =\frac{1}{2}(n-1)\omega_{n-1}|\psi_0|^2(E-|P|)\,.
    \end{equation}
\end{corollary}

In particular, weighted Sobolev spaces for spinors also admit a Poincaré-type inequality. Since we are primarily interested in the case $p=2$ and decay $q=(n-2)/2$, it holds that 
\begin{equation}\label{eq:PIneqSpin}
\|\psi\|_{L^2_{-q}} \leq C_P \|\tilde{\nabla} \psi\|_{L^2}\,,
\end{equation}
for all $\psi \in W^{1,2}_{-q}$ where $C_P$ is given by Eq.~\eqref{eq:PoincareConstantMfdmin}. Indeed, applying Eq.~\eqref{eq:PoincareConstantMfd} to $|\psi|$ and using Kato's inequality $|d|\psi|| \leq |\widetilde{\nabla} \psi|$ almost everywhere, we obtain the estimate. 

In what follows, we collect some more refined Poincaré-type and comparison connection inequalities that appear in the proof of the main theorem. Since they are not standard, we defer their proofs in \Cref{app:proofoflemma} and \Cref{app:proofoflemmaconst}. 

For asymptotically flat initial data sets $(\Sigma, h, \mathcal{K})$, a Poincaré-type inequality can be shown considering the connection $\nabla$, instead of $\tilde \nabla$. In \Cref{lemma:BoundConnections}, we show that there exists a constant $\mathcal{C_K}$ such that
\begin{equation}\label{eq:CK_def}
    \|\psi\|_{L^2_{-q}}\le C_P\|\tilde\nabla\psi||_{L^2}\le \mathcal{C_K}\|\nabla\psi\|_{L^2},
\end{equation}
for all $\psi \in W^{1,2}_{-q}$, where $q=(n-2)/2$.

None of these inequalities can be applied directly to the spinors of \Cref{cor:SpinorsEnergy}, since they are asymptotic to a nonzero constant spinor $\psi_0$. On the one hand, we could ask whether it is possible to compare the connections $\tilde \nabla$ and $\nabla$ when both $\tilde \nabla \psi$ and $\nabla \psi$ lie in $L^2$, as in \eqref{eq:CK_def}. The existence of nonzero $\nabla$-parallel spinors also shows that such inequalities could fail. On the other hand, assuming that the initial data set does not admit nonzero $\nabla$-parallel spinors, we show in \Cref{lemma:BoundConnections2} that  
\begin{equation}\label{eq:lambda_Caff_def}
    \lambda_{\nabla}\colonequals \inf_{\substack{\psi-\psi_0 \in W^{1,2}_{-q} \\ |\psi_0|=1}}  \int_\Sigma |\nabla \psi|^2 d\mu_h > 0 \quad \text{ and }  \quad  \mathcal{C}^2_{\mathrm{aff}} \colonequals\sup_{\substack{\psi-\psi_0 \in W^{1,2}_{-q}\\ |\psi_0|=1}} \frac{\|\tilde{\nabla} \psi\|^2_{L^2}}{\|\nabla \psi\|^2_{L^2}}  < \infty, 
\end{equation}
where $\psi_0$ denotes a constant spinor at infinity. Note that the quotient defining $\mathcal{C}^2_{\mathrm{aff}}$ is invariant under nonzero rescaling of $\psi$ and $\lambda_\nabla$ scales quadratically. Although constant spinors are defined by fixing a frame $e_i$ at infinity, both constants are invariant under asymptotic orthonormal frame changes that converge with error in $W^{1,2}_{-q}$. Thus, if the initial data set does not contain nonzero $\nabla$-parallel spinors, we have the following comparison inequality  
\begin{equation}\label{eq:PI_aff}
    \|\tilde\nabla\psi\|_{L^2}\le \mathcal{C}_{\mathrm{aff}} \|\nabla\psi\|_{L^2},
\end{equation}
for all spinors $\psi \in C^\infty(S(\Sigma))$ satisfying $\psi-\psi_0 \in W^{1,2}_{-q}$ for $\psi_0$ some nonzero constant spinor at infinity.

From now on, we reserve the notation $\psi$ for spinors that are asymptotic to a nonzero constant spinor $\psi_0$ and use $\phi$ for those that tend to zero at infinity. In particular, we are interested in the case $\phi \in W^{1,2}_{-q}(S(\Sigma))$, where $\phi = \psi - \psi_0$.

\section{The main theorem}
\label{sec:theorem}

In this section, we state our main result on the positive energy theorem under an averaged energy condition inspired by quantum energy inequalities (QEIs).

\begin{theorem}\label{Integrated DEC Positive Mass Theorem}
    Let $(\Sigma^n, h, \mathcal{K})$ be an n-dimensional asymptotically flat spin initial data set, where $n\geq3$. Assume that the initial data satisfies the averaged dominant energy inequality, i.e., there exist constants $C_0,C_1\geq0$ and $\delta>0$ such that
    \begin{equation}
    \label{eqn:averagedecf}
        \int_{\Sigma}(\rho-|J|)f^2 d\mu_h \geq -C_0\|f\|_{L^2_{\delta}}^2 -C_1\| df\|^2_{L^2_{\delta-1}} \text{ for all } f \in C^\infty_c(\Sigma).
    \end{equation}
Assume, moreover, that either (i) $C_0=0$ and $\lambda_\nabla = 0$, or (ii) the initial data set does not admit a nonzero $\nabla$-parallel spinor $\psi$ asymptotic to a constant spinor $\psi_0$ at infinity so $\lambda_\nabla>0$ (see \Cref{lemma:BoundConnections2}). If (ii) holds, further assume that
 \begin{equation}\label{eq:thm_constraints}
\widetilde{\Gamma}\colonequals \frac{\kappa}{2} (2C_0 C_P^2 + C_1)  \max\left\{ \left(\frac{\mathcal{C}_{\mathcal{K}}}{C_P}\right)^2, \mathcal{C}^2_{\mathrm{aff}}\right\}  < 1 \quad \text{ and }  \quad \kappa C_0 \|1\|_{L^2_{\delta}}^2\leq  (1-\widetilde{\Gamma}) \lambda_\nabla
\end{equation}
where $C_P$ is the Poincar\'e constant Eq.~\eqref{eq:PIneqSpin}, $\mathcal{C}_{\mathcal{K}}$, $\mathcal{C}_{\mathrm{aff}}$, and $\lambda_\nabla$ are the positive constants from Eq.~\eqref{eq:CK_def} and Eq.~\eqref{eq:lambda_Caff_def}, and $\kappa$ is the proportionality constant Eq.~\eqref{Einstein Equation}. Then,
$$E-|P|\ge 0,$$
where $(E, P)$ is the ADM energy-momentum vector of $(\Sigma, h, \mathcal{K})$. In particular, $E-|P|$ is positive if both inequalities in \eqref{eq:thm_constraints} are strict. If, in addition, $C_0=0$ and an improved asymptotic decay \footnote{See \cite[Theorems 3.1 and 3.2]{ChruscielMaerten:2006} for a precise definition.}, then $E-|P|=0$ if and only if $(\Sigma^n, h, \mathcal{K})$ embeds as an initial data set in Minkowski spacetime.
\end{theorem}

The condition Eq.~\eqref{eqn:averagedecf} is inspired by QEIs and makes use of a weighted $L^2_\delta$ bound with $\delta>0$ that controls the amount of negative energy even when the volume of the support of the test functions goes to infinity, which is compatible with the examples in \Cref{Classical Fields}. The main purpose of the assumption on $\lambda_\nabla$ is to rule out the existence of non-trivial $\nabla$-parallel spinors. From the proof, it is also clear that $\rho^2 \neq |J|^2$ somewhere prevents the existence of non-trivial $\nabla$-parallel spinors, which could be assumed instead. This is harmless for applications, since it is satisfied whenever the DEC holds strictly at some point ($\rho >|J|$), while allowing its violation elsewhere, which is expected in most of the physically relevant examples. Analytically, the nonexistence of parallel spinors is used to compare the spacetime connection $\nabla$ with the intrinsic connection $\tilde{\nabla}$ as operators in appropriate spaces via the positive constant $\mathcal{C}_{\mathrm{aff}}$. 

The energy condition and constants in \Cref{Integrated DEC Positive Mass Theorem} are considerably simplified for time-symmetric initial data sets, i.e., $\mathcal{K}=0$. In this setting, $|J|=0$ and $\rho = \frac{1}{2\kappa} \tilde{R}$  by Eq.~\eqref{Momentum Density} and Eq.~\eqref{Energy Density}. The constant $\mathcal{C}_{\mathcal{K}}$ is also simplified and is equal to $C_P$, while $\mathcal{C}_{\mathrm{aff}}$ can be taken to be $1$. In particular, there is also no need to assume that $\lambda_\nabla >0$ because $\lambda_\nabla =0$ trivially imply that $\tilde{R} = 0$ by Eq.~\eqref{eqn:Schrodinger-Lichnerowicz Formula} and that the ADM energy is nonnegative. Therefore, we also obtain a Riemannian positive mass theorem for time-symmetric initial data satisfying an averaged dominant energy inequality involving only the scalar curvature.

\begin{theorem}
     \label{Riemannian Positive Mass Result}
    Let $(\Sigma^n, h)$ be an n-dimensional asymptotically flat spin Riemannian manifold, where $n\geq3$. Assume that the averaged dominant energy inequality is satisfied, i.e., there exist constants $C_0,C_1\geq0$ and $\delta>0$ such that
    \begin{equation}\label{eq:thmRiemn_constraints}
         \frac{1}{2\kappa}\int_{\Sigma}\tilde{R} f^2 d\mu_h   \geq -C_0\|f\|_{L^2_{\delta}}^2 -C_1\| df\|^2_{L^2_{\delta-1}} \text{ for all } f \in C^\infty_c(\Sigma).
    \end{equation}
 Assume, in addition, that
\begin{equation}\label{eq:thmRiemn_constraints2}
\widetilde{\Gamma}\colonequals \frac{\kappa}{2} (2C_0 C_P^2 + C_1)  < 1 \quad \text{ and }  \quad   \kappa C_0 \|1\|_{L^2_{\delta}}^2 \le (1-\widetilde{\Gamma}) \lambda_{\tilde{\nabla}}
\end{equation}
where $\lambda_{\tilde\nabla}= \lambda_{\nabla}$ is the constant in Eq.~\eqref{eq:lambda_Caff_def}, $C_P$ is the Poincar\'e constant Eq.~\eqref{eq:PIneqSpin}, $\kappa$ is the proportionality constant Eq.~\eqref{Einstein Equation}. Then,
$$E\ge0,$$
where $E$ is the ADM energy of $(\Sigma, h)$. In particular, $E$ is positive if both inequalities in \eqref{eq:thmRiemn_constraints2} are strict. Assuming additionally that $C_0 = 0$, then $E=0$ if and only if $(\Sigma, h)$ is isometric to Euclidean space $(\RR^n, \delta)$.
\end{theorem}

Recall that any spacelike hypersurface $\Sigma$ in a $(3+1)$-dimensional spacetime $M$ induces an initial data set $(\Sigma, h, \mathcal{K})$ as described in \Cref{sec:InitialDataADMmass}. Since every orientable $3$-dimensional manifold is spin, the spin assumption is automatically satisfied in this setting. 

\subsection{Alternative energy conditions}\label{sec:alt_energ_cond}

In order to establish \Cref{Integrated DEC Positive Mass Theorem}, it is convenient to use an alternative energy condition implied by Eq.~\eqref{eqn:averagedecf}. For the proof, it suffices to consider the subspace $\RR + W^{1,2}_{-q} \subset W^{1,2}_{\delta}$, where $q=(n-2)/2$ and $\delta>0$. Using that $\rho,|J| \in L^1 \cap L^\infty$, a density argument extends Eq.~\eqref{eqn:averagedecf} to this subspace. More precisely, let $f - a \in W^{1,2}_{-q}$ for some $a \in \R $. Then, $f \in W^{1,2}_{\delta}$, and assuming that Eq.~\eqref{eqn:averagedecf} holds, we have
 \begin{align}
    \int_\Sigma(\rho-|J|) f^2 d\mu_h&\ge -C_0\|f\|_{L^2_{\delta}}^2 -C_1\|d f\|_{L^2_{\delta-1}}^2 \nonumber \\
  & \ge -2C_0( \|a\|_{L^2_{\delta}}^2 + \|f-a\|_{L^2_{\delta}}^2) - C_1 \|d f\|_{L^2}^2 \nonumber \\
 & \ge -2C_0\|a\|_{L^2_{\delta}}^2 -2C_0\|f-a\|_{L^2_{-q}}^2 - C_1\|d f\|_{L^2}^2 \nonumber \\
 & \ge -2C_0a^2\|1\|_{L^2_{\delta}}^2 -(2C_0 C_P^2 + C_1)\|d f\|_{L^2}^2,
\end{align}
where we used the usual weighted embeddings and the Poincaré inequality. 

In particular, we can express this estimate as
 \begin{equation}\label{eq:satisfy_weakAVG}
    \int_\Sigma(\rho-|J|)f^2d\mu_h \ge -C_\infty a^2 -\Gamma\|d f\|_{L^2}^2 \,,
\end{equation}
where $C_\infty = 2 C_0 \|1\|_{L^2_{\delta}}^2$ and $\Gamma = (2C_0 C_P^2 + C_1)$ for every $f - a \in W^{1,2}_{-q}$ for some $a \in \RR$.

Thus, on this subspace, the averaged energy condition implies a weaker inequality involving only the asymptotic constant and the $L^2$-norm of the derivative.  

\begin{remark}
    From the proof of \Cref{Integrated DEC Positive Mass Theorem}, it is clear that the theorem holds assuming only the above weaker energy condition \eqref{eq:satisfy_weakAVG} instead of the averaged energy condition \eqref{eqn:averagedecf}. More precisely, we assume that there exist constants $C_\infty, \Gamma\geq0$ such that
    \begin{equation}
    \label{eqn:altadec}
        \int_\Sigma(\rho-|J|)f^2d\mu_h \ge -C_\infty a^2 -\Gamma\|d f\|_{L^2}^2
        \,, \quad \text{for all} \quad f - a \in W^{1,2}_{-q},  
    \end{equation}
    where $a \in \RR$, $q=(n-2)/2$, and if $\lambda_\nabla>0$ these constants satisfy
    \be
    \widetilde{\Gamma}\colonequals \frac{\kappa}{2} \Gamma \max\left\{ \left(\frac{\mathcal{C}_{\mathcal{K}}}{C_P}\right)^2, \mathcal{C}^2_{\mathrm{aff}} \right\}  < 1 \quad \text{and}  \quad  \frac{\kappa}{2} C_\infty  \le (1-\widetilde{\Gamma}) \lambda_\nabla \,.
    \ee
\end{remark}

The proof of the positive energy theorem with an average energy condition largely follows Witten's proof \cite{Witten1981} which makes use of spinors. Since the energy condition of Eq.~\eqref{eq:satisfy_weakAVG} is applied to functions $f \in W^{1,2}_{-q}(\Sigma)$ rather than spinors, we need to show that the averaged dominant energy inequality Eq.~\eqref{eq:satisfy_weakAVG} also implies an average dominant energy inequality for spinors.

\begin{lemma}\label{lemma:SpinorsAVGineq}
    Let $(\Sigma^n, h, \mathcal{K})$ be an asymptotically flat spin initial data set, and let $q=\frac{n-2}{2}$. If the initial data set satisfies the averaged dominant energy inequality Eq.~\eqref{eq:satisfy_weakAVG} then
    \begin{equation}
    \label{eqn:weakAVG}
    \int_\Sigma (\rho - |J|) |\psi|^2 d\mu_\Sigma \geq -C_\infty |\psi_0|^2  - \Gamma\|\tilde{\nabla}\psi\|^2_{L^2} \quad \text{for all } \psi-\psi_0  \in W^{1,2}_{-q}(S(\Sigma)),
    \end{equation} 
    where $\psi_0$ is a constant spinor and with the same constants $C_\infty$ and $\Gamma$ in Eq.~\eqref{eq:satisfy_weakAVG}.
\end{lemma}

\begin{proof}
    Let $\psi_0$ be a constant spinor and $\psi -\psi_0\in W^{1,2}_{-q}$ with $q=(n-2)/2$, and set $f = |\psi|$. Note that the norm preserves regularity and decay rate, then $f-a \in W^{1,2}_{-q}(\Sigma)$, where $a= |\psi_0|$. Since $f$ is an admissible test function by the density argument discussed above, Eq.~\eqref{eqn:altadec} implies that there exist constants $C_\infty, \Gamma\geq0$ such that
    \begin{equation}
    \label{eqn:spinorsenergy}
        \int_\Sigma (\rho - |J|) |\psi|^2 d\mu_\Sigma \geq -C_\infty |\psi_0|^2 - \Gamma\| \tilde{\nabla} |\psi| \|^2_{L^2} \,.
    \end{equation}
    We now estimate the gradient term. By Kato's inequality, we have
    \begin{equation}
    |\tilde{\nabla} |\psi| |=|d|\psi||\leq |\tilde{\nabla}\psi| \quad \text{a.e},
    \end{equation}
    and substituting this estimate into the previous inequality concludes the claim.
\end{proof}

\subsection{Injectivity of the Dirac-Witten operator}
\label{sec:inj_dirac}

To continue with the proof, we shall first show that for asymptotically flat spin initial data sets satisfying the averaged dominant energy condition, we can construct a nontrivial spinor $\psi$ satisfying $\mathscr{D} \psi = 0 $ that approaches the constant spinor $\psi_0\neq 0$ in \Cref{cor:SpinorsEnergy}. A key result of \cite{Witten1981} shows that if $\psi$ decays sufficiently fast to zero at infinity, then $\psi = 0$ throughout $\Sigma$. More precisely, we show that the Dirac-Witten operator $\mathscr D$ on $W^{1,2}_{-q} $ is injective, where $q=(n-2)/2$, hence if $\phi \in W^{1,2}_{-q}$ and $\mathscr D\phi = 0$, then $\phi=0$. We shall now show this remains true under the energy condition in \Cref{Integrated DEC Positive Mass Theorem}, as well as showing that we can find a solution spinor $\psi$ to $\mathscr D\psi = 0$ where $\psi \to \psi_0$ by showing that $\mathscr D: W^{1,2}_{-q} \to  L^{2}_{-q-1}$ is an isomorphism.

\begin{prop}\label{prop:IsoDiracIDS}
   Let $(\Sigma^n, h, \mathcal{K})$ be an n-dimensional asymptotically flat spin initial data set, where $n\geq3$, and let $q=\frac{n-2}{2}$. Assume that the initial data satisfies the averaged energy inequality, i.e., there exists a constant $\Gamma\geq 0$ such that
    \begin{equation}
    \label{eqn:adeispinor}
        \int_{\Sigma}(\rho-|J|) f^2 d\mu_h \geq -\Gamma\| df\|^2_{L^2} \, \text{ for all } f \in W^{1,2}_{-q}(\Sigma).
    \end{equation}
 Assume, in addition, that $\widetilde{\Gamma}\colonequals \frac{\kappa}{2} \Gamma \left(\frac{\mathcal{C}_{\mathcal{K}}}{C_P}\right)^2  < 1$ where $C_P$ is the Poincar\'e constant Eq.~\eqref{eq:PIneqSpin}, $\mathcal{C}_{\mathcal{K}}$ is the constant in \eqref{eq:CK_def}, and $\kappa$ is the proportionality constant Eq.~\eqref{Einstein Equation}. Then the operator
    \begin{equation}
        \mathscr D:W^{1,2}_{-q}(S(\Sigma))\to L^2_{-q-1}(S(\Sigma)),
    \end{equation}
is an isomorphism.
\end{prop}
\begin{proof}
    The proof here largely follows the usual proof in \cite{GeometricRelativity,GeometricRelativityErratum} using that the Dirac-Witten operator is a Fredholm operator of index zero and proving injectivity under the dominant energy condition, but here we assume the averaged energy condition in Eq.~\eqref{eqn:adeispinor}.

    For this proof, recall that the map
    \begin{equation}
        \tilde{\mathscr D}:W^{1,p}_{s}(\tilde S(\Sigma))
    \longrightarrow
    L^p_{s-1}(\tilde S(\Sigma)) \,,
    \end{equation}
    is a Fredholm operator with index zero for $1-n<s<0$ and $p>1$ \cite{Bartnik}. In particular, the operator $\mathscr D$ can be written as $\mathscr{D} = \tilde{\mathscr{D}} - \frac{1}{2}\text{tr}(\mathcal{K})e_0$. It is easy to see that $\tilde{\mathscr{D}}$ can be continuously deformed to $\mathscr D$ in the operator norm topology as $\mathcal{K}$ decays faster than $|x|^{-1}$ and then is a compact perturbation of $\tilde{\mathscr{D}}$ (see \eqref{eq:decayK}). Since continuous deformation in the operator norm topology preserves the index, $\mathscr D$ is also a Fredholm operator of index zero. In particular, for $p=2$, $s=-q$, injectivity of the map ${\mathscr{D}}:W^{1,2}_{-q}\to L^2_{-q-1}$ implies surjectivity, and hence ${\mathscr{D}}$ is an isomorphism as long as it is injective. 
    
    In what follows, we establish an injectivity estimate for $\mathscr{D}$ and conclude that the operator is injective if the constraints on the constants are satisfied. Let $\phi\in W^{1,2}_{-q}(S(\Sigma))$, then, by \Cref{cor:SpinorsEnergy}, we have that 
    \begin{equation}
                \int_\Sigma \bigg(|\nabla\phi|^2-|{\mathscr D}\phi|^2+\frac{\kappa}{2}\langle \phi,  (\rho+Je_0)\cdot \phi \rangle \bigg)d\mu_h =0,
                \label{eq:DiracInjectivity Test}
    \end{equation}
    or equivalently that
    \begin{equation}
        \|\nabla\phi\|^2_{L^2}+\int_\Sigma\frac{\kappa}{2}\langle \phi,  (\rho+Je_0)\cdot \phi \rangle d\mu_h = \|\mathscr D\phi\|^2_{L^2}.
    \end{equation}
    Then, applying \Cref{lemma:SpinorsAVGineq} with $\psi_0=0$, we have the following estimate
    \begin{align} 
        \|\mathscr D\phi\|^2_{L^2} & \ge \|\nabla\phi\|^2_{L^2}+\int_\Sigma\frac{\kappa}{2}(\rho-|J|) |\phi|^2 d\mu_h \label{eq:dirac_estimate_inj}\\
        & \ge \|\nabla\phi\|^2_{L^2}-\frac{\kappa}{2}\Gamma \|\tilde\nabla\phi\|^2_{L^2}\,.\nonumber
        \label{Eqn:DiracNormInequality}
    \end{align}
    
    In order to compare $\nabla$ and $\tilde\nabla$, we use Eq.~\eqref{eq:CK_def} (or \Cref{lemma:BoundConnections}), to obtain a constant $\mathcal{C_K}$ such that
    \begin{equation}\label{eq:CK_def2}
        \|\phi\|_{L^2_{-q}}\le C_P\|\tilde\nabla\phi||_{L^2}\le \mathcal{C_K}\|\nabla\phi\|_{L^2},
    \end{equation}
    for all $\phi \in W^{1,2}_{-q}$, where $q=(n-2)/2$. Using the estimate of Eq.~\eqref{eq:CK_def2}, we obtain
    \begin{align}
         \|\nabla\phi\|^2_{L^2}+\int_\Sigma\frac{\kappa}{2}(\rho-|J|) |\phi|^2 & \ge \|\nabla\phi\|^2_{L^2}-\frac{\kappa}{2}\Gamma\|\tilde\nabla\phi\|^2_{L^2} \nonumber \\
        & \ge{ \left(\left(\frac{C_P}{\mathcal{C}_{\mathcal{K}}}\right)^2 -\frac{\kappa}{2} \Gamma \right)} \|\tilde\nabla\phi\|^2_{L^2} \nonumber\\
            & \ge \underbrace{\left(1 - \frac{\kappa}{2} \Gamma \left(\frac{\mathcal{C}_{\mathcal{K}}}{C_P}\right)^2\right)}_{=(1-\widetilde{\Gamma})} \left(\frac{C_P}{\mathcal{C}_{\mathcal{K}}}\right)^2 \|\tilde\nabla\phi\|^2_{L^2},
    \end{align}
    that is,
    \begin{align}\label{eq:energycond_estimate}
          \|\nabla\phi\|^2_{L^2}+\int_\Sigma\frac{\kappa}{2}(\rho-|J|) |\phi|^2 \geq (1-\widetilde{\Gamma})  \left(\frac{C_P}{\mathcal{C}_{\mathcal{K}}}\right)^2\|\tilde\nabla\phi\|^2_{L^2} \,.
    \end{align}
   Since the average dominant energy inequality in \Cref{prop:IsoDiracIDS} implies that $1-\widetilde{\Gamma}>0$, by the Poincar\'e inequality Eq.~\eqref{eq:PIneqSpin} and the estimate Eq.~\eqref{eq:dirac_estimate_inj}, we have that
\begin{equation}
    \left(\frac{\mathcal{C}_{\mathcal{K}}}{C_P}\right)^2  (1+C_P^2)\|\mathscr D\phi\|^2_{L^2} \geq (1-\widetilde{\Gamma}) \|\phi\|^2_{W^{1,2}_{-q}} \,.
    \label{Eqn:DiracCoerciveEstimate}
\end{equation}
     Thus, for a spinor $\phi$ satisfying the Dirac equation $\mathscr D \phi=0$, we then have
    \begin{equation}
        0 \ge  (1-\widetilde{\Gamma}) \|\phi\|^2_{W^{1,2}_{-q}}.
    \end{equation}
    which ensures that $\phi=0$, and so $\mathscr D$ is injective.
    \end{proof}

\subsection{Proof of the theorems} \label{sec:main_proofs}

In this section, we prove the Theorem~\ref{Integrated DEC Positive Mass Theorem} using the results of the previous section. The proof follows an approach similar to that presented in \cite{ParkerTaubes1982,GeometricRelativity}. We shall show that, under the stated bounds on the constants, the averaged energy condition assumed here provides sufficient control to carry the argument through. 

\begin{proof}[Proof of Theorem~\ref{Integrated DEC Positive Mass Theorem}] 

Recall that from the discussion in \Cref{sec:alt_energ_cond}, the energy condition \eqref{eqn:averagedecf} assumed in this theorem can be written as
 \begin{equation}\label{eq:energy_cond_proof}
    \int_\Sigma(\rho-|J|)f^2d\mu_h \ge -C_\infty a^2 -\Gamma\|d f\|_{L^2}^2 \,,
\end{equation}
where $C_\infty = 2 C_0 \|1\|_{L^2_{\delta}}^2$ and $\Gamma = (2C_0 C_P^2 + C_1)$ for every $f - a \in W^{1,2}_{-q}$ for some $a \in \RR$. Henceforth, we use the notation $C_\infty$ and $\Gamma$. We start by showing the nonnegativity in two cases.

\begin{itemize}
\itemindent=-17pt
    \item Case 1: Assume $\lambda_\nabla>0$ and the constraints of Eq.~\eqref{eq:thm_constraints}.
\end{itemize}
\noindent From $\lambda_\nabla>0$ and the constraints \eqref{eq:thm_constraints}, the constants in \eqref{eq:energy_cond_proof} satisfy
\begin{equation}\label{eq:constraints_proof}
    \widetilde{\Gamma}\colonequals \frac{\kappa}{2} \Gamma \max\left\{ \left(\frac{\mathcal{C}_{\mathcal{K}}}{C_P}\right)^2, \mathcal{C}^2_{\mathrm{aff}} \right\}  < 1 \quad \text{ and }  \quad  \frac{\kappa}{2} C_\infty  \le (1-\widetilde{\Gamma}) \lambda_\nabla,
\end{equation}
where $\lambda_\nabla$ and $\mathcal{C}_{\mathrm{aff}}$ are defined in \eqref{eq:lambda_Caff_def}. 

Let $\psi_0$ be the constant spinor at infinity as in \Cref{cor:SpinorsEnergy}, and let $\eta = -\mathscr D \psi_0$. In particular, $\eta \in L^2(S(\Sigma))$. The bound $\frac{\kappa}{2} \Gamma \left(\frac{\mathcal{C}_{\mathcal{K}}}{C_P}\right)^2\leq \widetilde{\Gamma} <1$ obtained from \eqref{eq:constraints_proof} shows that the Dirac-Witten operator $\mathscr D:W^{1,2}_{-q}\to L^2$ is an isomorphism, by \Cref{prop:IsoDiracIDS}. Then, there exists $\xi \in W^{1,2}_{-q}$ such that $ \mathscr{D}\xi = \eta$. Define $\psi \colonequals \psi_0 + \xi$, and note that $\psi-\psi_0 \in W^{1,2}_{-q}$ and $\mathscr{D} \psi = 0$. By \Cref{cor:SpinorsEnergy}, we have that 
\begin{equation}\label{E-|P| Is Positive}
        \frac{1}{2}(n-1)\omega_{n-1}|\psi_0|^2(E-|P|) \geq \int_\Sigma\bigg(|\nabla\psi|^2+\frac{\kappa}{2}(\rho-|J|)|\psi|^2\bigg)d\mu_h.
\end{equation}
According to \Cref{lemma:SpinorsAVGineq}, the averaged dominant energy condition for test functions \eqref{eq:energy_cond_proof} holds for spinors as well. So applying Eq.~\eqref{eqn:weakAVG}
\begin{align}\label{eqn:inequalitypsi}
            \int_\Sigma\bigg(|\nabla\psi|^2+\frac{\kappa}{2}(\rho-|J|)|\psi|^2\bigg)d\mu_h    & \geq   \|\nabla\psi\|^2_{L^2} -\frac{\kappa}{2}C_\infty |\psi_0|^2 -\frac{\kappa}{2}\Gamma  \|\widetilde{\nabla}\psi\|^2_{L^2}.
\end{align}

The assumption $\lambda_\nabla>0$ guarantees the nonexistence of nontrivial $\nabla$-parallel spinors, then we can apply the Poincaré-inequality for spinors that are asymptotic to constant spinors \eqref{eq:PI_aff} to estimate 
\begin{align}\label{eq:Caff_estimate}
            \int_\Sigma\bigg(|\nabla\psi|^2+\frac{\kappa}{2}(\rho-|J|)|\psi|^2\bigg)d\mu_h   & \geq   \|\nabla\psi\|^2_{L^2} -\frac{\kappa}{2}C_\infty |\psi_0|^2 -\mathcal{C}_{\mathrm{aff}}^2 \frac{\kappa}{2}\Gamma  \|\nabla\psi\|^2_{L^2},
\end{align}
where $\mathcal{C}_{\mathrm{aff}}$ is defined in \eqref{eq:lambda_Caff_def}.

From the bounds on $\Gamma$ and $C_\infty$ in \eqref{eq:constraints_proof} and using that $\|\nabla \psi\|^2_{L^2} \geq \lambda_\nabla |\psi_0|^2$, we have
\begin{align}
            \int_\Sigma\bigg(|\nabla\psi|^2+\frac{\kappa}{2}(\rho-|J|)|\psi|^2\bigg)d\mu_h    & \geq   -\frac{\kappa}{2} C_\infty |\psi_0|^2 +(1-\widetilde{\Gamma})\|\nabla \psi\|^2_{L^2} \nonumber \\
            &\geq -(1-\widetilde{\Gamma})  \lambda_\nabla |\psi_0|^2 + (1-\widetilde{\Gamma})  \lambda_\nabla |\psi_0|^2 = 0 \,, 
\end{align}
which implies $E-|P| \geq 0$. If the inequalities in \eqref{eq:constraints_proof} hold strictly, then $\frac{\kappa}{2}C_\infty < (1-\tilde{\Gamma})\lambda_\nabla$ and using this strict bound in the previous estimate yields $E-|P|>0$, establishing the strict and positive case.

\begin{itemize}
    \itemindent=-17pt
    \item Case 2: Assume $\lambda_\nabla=0$ and $C_0 = 0$.
\end{itemize}

\noindent From the assumption and the averaged energy condition \eqref{eq:energy_cond_proof}, we have that
\be
C_\infty = C_0 = \lambda_\nabla \colonequals \inf_{\substack{\psi-\psi_0 \in W^{1,2}_{-q}\\ |\psi_0|=1}}  \int_\Sigma |\nabla \psi|^2 d\mu_h  = 0 \,.
\ee

By \Cref{lemma:BoundConnections2}, there exists a constant spinor $\psi_0$, with $|\psi_0|=1$, and a $\nabla$-parallel spinor $\psi$ such that $\psi -\psi_0 \in W^{1,2}_{-q}$. Since $\nabla \psi = 0$, we have $\mathscr{D}\psi=0$, and the Schr\"odinger-Lichnerowicz formula (\Cref{Schrodinger-Lichnerowicz Formula}) gives
\begin{equation}\label{eq:parallel_spinor_proof}
    \frac{\kappa}{2}(\rho+Je_0)\psi=0 \,,
\end{equation}
pointwise. Moreover, $\psi$ is nowhere vanishing since a parallel section is completely determined by its value at one point by the uniqueness of linear ODEs and $|\psi_0|\neq 0$. In particular, it is not hard to see that $(Je_0)^2= |J|^2 \operatorname{Id}$ and then $\rho^2 - |J|^2 = 0$. From this, we have $\rho  = \pm |J| $ and $\rho - |J| \leq 0$ pointwise.

On the other hand, applying Eq.~\eqref{eq:energy_cond_proof}  with $a=f=1$ and using $C_\infty=0$, gives 
\begin{equation}
    \int_{\Sigma}(\rho-|J|) d\mu_h   \geq 0.
\end{equation}
By continuity, if $\rho -|J|<0$ somewhere, then the integral would be strictly negative. Therefore, $\rho-|J|=0$ everywhere, and the pointwise dominant energy condition is satisfied with equality. Trivially, the spacetime positive mass theorem implies that $E-|P|\geq 0$. This concludes the proof for the nonnegativity.\\

Now, we proceed to the rigidity case. Note that $C_0=0$ and $\lambda_\nabla>0$ together with the constraints in \eqref{eq:constraints_proof} implies $E-|P|>0$ by Case 1. Therefore, the only remaining relevant case is $C_0=C_\infty=0$ and $\lambda_\nabla=0$. From Case 2, we know $C_\infty=0$ and $\lambda_\nabla = 0$ implies that the dominant energy condition is satisfied pointwise. Consequently, the result follows by the usual spacetime positive mass theorem, i.e., $(\Sigma^n, h, \mathcal{K})$ embeds as an initial data set in Minkowski spacetime if the initial data set has improved decay \cite{BeigChrusciel:1996,ChruscielMaerten:2006,Huang:2019lnr} (also see \cite{HirschHuang:2025} for counterexamples).

\end{proof}

\begin{proof}[Proof of Theorem \ref{Riemannian Positive Mass Result}]
    The Riemannian case reduces to the case where $\mathcal{K}=0$. Since $\mathcal{K}=0$, the averaged dominant energy condition is simplified and it implies that the Dirac-Witten operator $\mathscr D:W^{1,2}_{-q}\to L^2$ is an isomorphism with the constraints in \eqref{eq:thmRiemn_constraints2} by \Cref{prop:IsoDiracIDS}. Using the same notation and argument from the proof of \Cref{Integrated DEC Positive Mass Theorem}, we find a harmonic spinor $\psi$ asymptotic to a constant spinor $\psi_0$ such that $\psi -\psi_0 \in W^{1,2}_{-q}$ and
    \begin{align}
           \frac{1}{2}(n-1)\omega_{n-1}|\psi_0|^2 E   & =  \int_\Sigma\bigg(|\nabla\psi|^2+\frac{1}{4} \tilde{R}|\psi|^2 \bigg) d\mu_h.
    \end{align}
    Applying the energy condition to the scalar curvature $\tilde{R}$, we have
    \begin{align}
           \frac{1}{2}(n-1)\omega_{n-1}|\psi_0|^2 E   & \geq   \|\widetilde\nabla\psi\|^2_{L^2} -\frac{\kappa}{2}C_\infty |\psi_0|^2 -\frac{\kappa}{2}\Gamma  \|\widetilde{\nabla}\psi\|^2_{L^2} \nonumber \\
        & \geq   (1-\widetilde{\Gamma})\|\widetilde\nabla\psi\|^2_{L^2} -\frac{\kappa}{2}C_\infty |\psi_0|^2 \nonumber \\
           & \geq (1-\widetilde{\Gamma}) \Big( \|\widetilde{\nabla}\psi\|^2_{L^2} -\lambda_\nabla |\psi_0|^2 \Big)\geq 0 \,,
    \end{align}
    from which $E \geq0$ follows. Note that it was not necessary to compare the spacetime and the hypersurface connection in this case. Positivity of $E$ follows by assuming the strict inequalities as in the proof of \Cref{Integrated DEC Positive Mass Theorem}.

    For the rigidity case, $E=0$ and the left-hand side of the above expression is zero. Assuming that $C_\infty=C_0 \equiv 0$ and $(1-\widetilde{\Gamma})>0$, we obtain that 
    \begin{equation}
        (1-\widetilde{\Gamma}) \|\widetilde{\nabla}\psi\|^2_{L^2} \leq 0 \,,
    \end{equation}
    then $\|\widetilde{\nabla}\psi\|^2_{L^2}=0$ and $\psi$ is a $\widetilde{\nabla}$-parallel spinor. 
    
    Now, we follow \cite[Theorem 5.12]{GeometricRelativity} in order to show flatness. Observe that the same construction holds for any choice of constant spinor, which shows the existence of a parallel spinor asymptotic to it. We thus can construct a basis $\{\psi_i\}$ of linearly independent spinors such that $\psi_i$ is asymptotic to $e_i \cdot \psi_0$ and $\widetilde{\nabla}\psi_i=0$. Then, we can obtain a vector field $V_i$ satisfying
    \be
    \langle V_i, w \rangle = Re \langle w \cdot \psi, \psi_i\rangle \,,
    \ee
    where $w$ is a vector and $\psi$ is the original parallel spinor that is asymptotic to $\psi_0$. These vector fields satisfy $\nabla V_i=0$ and $V_1,\ldots, V_n$ is global basis of parallel vector fields, which implies that $(\Sigma, h)$ is flat and then isometric to Euclidean space.
\end{proof}

\begin{remark}[Initial data sets with boundary]
As stated, \Cref{Integrated DEC Positive Mass Theorem} cannot be applied to initial data sets $(\Sigma, h, \mathcal{K})$ with a smooth compact marginally outer trapped surface (MOTS) $\partial \Sigma$ as their inner boundary that arise in black hole solutions of general relativity. Nevertheless, the averaged energy condition Eq.~\eqref{eqn:averagedecf} can also be defined on manifolds with boundary, allowing test functions with \emph{nonzero boundary values}, and the constants $C_P$, $\mathcal{C_K}$, $\mathcal{C}_{\mathrm{aff}}$, and $\lambda_\nabla$ retain their definitions. Under the same hypotheses, the arguments of \Cref{lemma:BoundConnections,lemma:BoundConnections2} also extend to this setting. To adapt the proof, the idea is to find a solution $\psi$ of $\mathcal{D}\psi = 0$ such that $\psi$ is asymptotic to a constant spinor $\psi_0$ at infinity, with an appropriate boundary condition on $\partial \Sigma$ \cite{Gibbons,GeometricRelativity}. Manifolds with boundary obtain one extra boundary term in the equations of \Cref{cor:SpinorsEnergy}, and this boundary condition forces its integrand to be proportional to the outgoing null expansion $\theta^+$, which vanishes on $\partial \Sigma$ by the definition of a MOTS. Assuming the averaged dominant energy condition with the same constraints as in \Cref{Integrated DEC Positive Mass Theorem}, computations similar to those in the proof of the Theorem, together with the corresponding elliptic boundary theory, show that the Dirac-Witten operator with this boundary condition is an isomorphism and that $E-|P|\ge0$. It is important to point that the examples in the following section are not directly compatible with test functions applied to nonzero boundary values and may require additional hypotheses on the fields.
\end{remark}

\begin{remark}[Stability of Minkowski spacetime]
    A related spacetime rigidity result states that, under appropriate global hypotheses, a spacetime satisfying the DEC and admitting a complete asymptotically flat Cauchy hypersurface with zero ADM energy, $E=0$, must be Minkowski spacetime. The spacetime DEC implies that any initial data set induced by it satisfies the DEC, so any averaged energy condition of the type given in Eq.~\eqref{eqn:averagedecf} is trivially satisfied. In seeking weaker energy conditions that yield such a result, one can try to propose a condition depending only on the induced initial data of a fixed foliation or merely on the smallness of the violation, however, this does not yield this spacetime rigidity. For instance, a spacetime with metric $g = -N(t,x)dt^2 + dx^2_1+\ldots+dx^2_{n}$, where $N>0$ is smooth, has ADM energy equal to zero on each constant $t$ slice, and it must violate the spacetime DEC somewhere if $N$ depends nontrivially on $x$, even when $N$ is arbitrarily close to $1$. Therefore, fixed-slicing conditions in the spacetime, and possibly averaged spacetime energy conditions, seem insufficient to force the original spacetime to be Minkowski when used in place of the pointwise DEC.
\end{remark}

\section{Application to the classical non-minimally coupled scalar field}
\label{Classical Fields}

In this section, we will explore how energy inequalities, similar to Eq.~\eqref{eqn:averagedecf} can originate in the case of the classical non-minimally coupled field. The classical non-minimally coupled scalar field is an example that violates the pointwise DEC \cite{Barcelo:1999hq,Fliss:2023rzi}\footnote{We should note that the non-minimally coupled field, with a conformal transformation and a field redefinition can become minimally coupled, thus satisfying the DEC. However, the equivalence of these two frames is not obvious \cite{Faraoni:1998qx}. We thank Chris Fewster for pointing out this fact.}. However, as we are going to show it satisfies an inequality of the form of Eq.~\eqref{eqn:averagedecf} and thus a positive energy theorem. We begin with the time-symmetric case and then proceed with the non-time-symmetric one. We also assume, to maintain the asymptotic flatness condition, sufficient decay conditions on the scalar field $\phi$ and its derivatives. With these assumptions and imposing the relevant conditions on the constants, we can apply the \Cref{Integrated DEC Positive Mass Theorem} for the non-minimally coupled scalar field.

\subsection{A time-symmetric initial data slice for the non-minimally coupled scalar field}
\label{Time-Symmetric Bound}

We begin with a brief summary of the properties of the non-minimally coupled scalar field in $(n+1)-$spacetime dimensions.

In a spacetime $(M^{n+1}, g)$, the non-minimally coupled scalar field $\phi$ with mass $m$ has Lagrangian density
\begin{equation}
    \mathscr{L}[\phi]= \frac{1}{2}[(\nabla\phi)^2+(m^2+\xi R)\phi^2] \,,
\label{Non Minimally Coupled Lagrangian}
\end{equation}
where $(\nabla\phi)^2 = g^{\mu\nu}\nabla_\mu \phi \nabla_\nu \phi$ and $R$ is the spacetime Ricci scalar. The constant $\xi$ is the coupling constant of the field with the curvature. A special value of $\xi$ in $n+1-$spacetime dimensions is $\xi_c=\frac{n-1}{4n}$, that is called the conformal coupling \cite{Fewster:2018pey}. Here we will keep $\xi$ general but later impose conditions following the physical considerations that $\xi \in [0, 1/4]$, where $\xi_c < 1/4$ for all $n$.

If we vary the action in respect to the metric we get the stress-energy tensor 
\begin{equation}
\begin{aligned}
T_{\mu\nu}
&= (1 - 2\xi)(\nabla_\mu \phi)(\nabla_\nu \phi)
- \frac{1}{2}(1 - 4\xi) g_{\mu\nu}\!\left( m^2 \phi^2 + (\nabla\phi)^2 \right)
\\[4pt]
&\quad
- \xi \left( 2\phi\nabla_\mu\nabla_\nu\phi - R_{\mu\nu}\phi^2 \right)
- \frac{1}{2}(1 - 4\xi)\xi R\phi^2\, g_{\mu\nu}n\,,
\label{Energy Momentum Tensor}
\end{aligned}
\end{equation}
``on shell'' where the field obeys the equation of motion
\be
\label{eqn:eom}
(-\nabla^
\mu\nabla_\mu+m^2+\xi R)\phi=0 \,.
\ee

To obtain an inequality of the form of Eq.~\eqref{eqn:averagedecf}, we need to consider a spacelike hypersurface $\Sigma$, which has a unit timelike vector $n^\mu$, and an induced Riemannian metric $h_{\mu\nu}$ such that we can write $g_{\mu\nu} = h_{\mu\nu}-n_\mu n_\nu$. It is also convenient to decompose the covariant derivative, $\nabla_\mu$, into a timelike derivative, $n^\mu \nabla_\mu$, and a spacelike derivative, $\nabla_i := h_i ^{\ \nu}\nabla_\nu$, by noting that
\begin{equation}
    \nabla_\mu \phi = g_\mu ^{\ \nu}\nabla_\nu \phi= (h_\mu ^{\ \nu}-n_\mu n^\nu)\nabla_\nu \phi.
    \label{Grad phi Decomposition}
\end{equation}
Therefore, we can calculate the energy density $\rho$ using the energy momentum tensor in Eq.~\eqref{Energy Momentum Tensor} as
\begin{equation}
\begin{aligned}
\rho 
= T_{\mu\nu} n^\mu n^\nu
&= (1 - 2\xi)\dot{\phi}^{2}
+ \tfrac12 (1 - 4\xi)\!\left( m^2 \phi^2 + (\nabla\phi)^2 + \xi R \phi^2 \right)
\\[4pt]
&\quad
- 2\xi\phi n^\mu n^\nu \nabla_\mu \nabla_\nu \phi
+ \xi R_{\mu\nu} n^\mu n^\nu \phi^2.
\label{NMC Energy Density Raw}
\end{aligned}
\end{equation}
Eq.~\eqref{NMC Energy Density Raw} can be simplified by applying the derivative decomposition of Eq.~\eqref{Grad phi Decomposition}, so that $(\nabla\phi)^2 = (h^\mu_{\ \nu}\nabla_\mu\phi)^2-\dot\phi^2$. Substituting in this relation we get
\begin{equation}
\begin{aligned}
\rho &= \frac{1}{2}\dot{\phi}^{2}
+ \tfrac12 (1 - 4\xi)\!\left( m^2 \phi^2 + (h^{\mu}_{\ \nu}\nabla_\mu\phi)^2 + \xi R \phi^2 \right)
\\[4pt]
&\quad
- 2\xi \phi  n^\mu n^\nu \nabla_\mu \nabla_\nu \phi
+ \xi  R_{\mu\nu} n^\mu n^\nu  \phi^2 .
\end{aligned}
\end{equation}
A second simplification we can apply is to use the field equation Eq.~\eqref{eqn:eom}. In particular, for such a Lagrangian density, the equations of motion for $\phi$ are,
\begin{equation}
    g^{\mu\nu}\nabla_\mu \nabla_\nu \phi = (h^{\mu\nu}-n^\mu n^\nu)\nabla_\mu\nabla_\nu \phi = (m^2+\xi R)\phi.
    \label{phi EoM}
\end{equation}
Recalling $\Delta_h\phi :=h^{\mu\nu}\nabla_\mu \nabla_\nu \phi-\mathcal{K} \dot{\phi}=h^{\mu\nu}\nabla_\mu \nabla_\nu \phi$ for a time-symmetric $\Sigma$ as the extrinsic curvature tensor $\mathcal{K}_{ij}$ of $\Sigma$ is zero. The quantity $\Delta_h$ is the Laplacian with respect to $\Sigma$ and we see that
\begin{equation}
    -2\xi \phi n^\mu n^\nu \nabla_\mu \nabla_\nu \phi = 2\xi(m^2+\xi R)\phi^2-2\xi\phi\Delta_h\phi.
\end{equation}
The energy density $\rho$ now becomes
\begin{equation}
    \rho = \frac{1}{2}(\dot\phi^2+m^2\phi^2+\xi R\phi^2)+\frac{(1-4\xi)}{2}(h^{\mu}_{\ \nu}\nabla_\mu\phi)^2-2\xi\phi\Delta_h\phi +\xi R_{\mu\nu}n^\mu n^\nu \phi^2.
\end{equation}
Finally, we can simplify this equation to obtain the energy density $\rho$ entirely in terms of hypersurface quantities. In particular, we can use the Einstein equations to write,
\begin{equation}
\label{eqn:riemmanexp}
    R_{\mu\nu}n^\mu n^\nu = \kappa T_{\mu\nu}n^\mu n^\nu + \frac{1}{2}R g_{\mu\nu}n^\mu n^\nu  = \kappa\rho -\frac{1}{2}R \,.
\end{equation}
With this substitution, we are left with no $R$ dependency and
\begin{equation}
    (1-\kappa\xi \phi^2)\rho = \frac{1}{2}(\dot\phi^2 + m^2\phi^2 +(1-4\xi)(h^{\mu}_{\ \nu}\nabla_\mu\phi)^2) - 2\xi\phi\Delta_h\phi \ge -2\xi\phi\Delta_h\phi \,,
    \label{Mu inequality}
\end{equation}
where the final inequality has been obtained by noticing that the first terms on the right hand side of Eq.~\eqref{Mu inequality} are non-negative if $\xi \in [0,\frac{1}{4}]$. We note that $\xi_c < 1/4$ for any spacetime dimension.

Here, as we consider the hypersurface $\Sigma$ to be time-symmetric, the extrinsic curvature tensor $\mathcal{K}_{ij}$ of $\Sigma$ is zero. Thus, by \Cref{Energy Density,Momentum Density}, we find that 
\be
|J| = 0\,, \qquad \text{and} \qquad \rho = \frac{\tilde{R}}{2\kappa} \,,
\ee
where $\tilde{R}$ is the Ricci scalar of the hypersurface $\Sigma$.

From Eq.~\eqref{Mu inequality} we can see that for $\xi>0$, there is a critical value of $\phi$ where the coefficient becomes negative. A change of sign there is also a change of sign of the coefficient of the stress-tensor which means the change of the sign of the Einstein equation. This is considered unphysical (see e.g. \cite{Fliss:2023rzi}) as then the values of the field would approach the Planck scale and we will not discuss this case here. Thus we add a further constraint on the maximum amplitude of the field within the initial data, $\Sigma$, 
\begin{equation}
    \|\phi\|_{L^\infty}<\frac{1}{\sqrt{\kappa\xi}}\,.
\end{equation}
As, with this assumption, the coefficient of $\rho$ in \Cref{Mu inequality} is strictly positive, we can rearrange the inequality and after integrating against $f^2$, we see that 
\begin{equation}
    \int_\Sigma \rho f^2d\mu_h \ge -2\xi\int_\Sigma\frac{\phi\Delta_h\phi}{1-\kappa\xi \phi^2} f^2d\mu_h \,.
\end{equation}
Therefore, using
\begin{equation}
\frac{\phi}{      (1-\kappa\xi \phi^2)}\Delta_h\phi = \operatorname{div}_h\left(\frac{\phi}{      (1-\kappa\xi \phi^2)} \nabla^h\phi\right) - \frac{(1+\kappa\xi \phi^2)}{(1-\kappa\xi \phi^2)^2}|\nabla^h \phi|^2\, ,
\end{equation}
we find
\begin{equation}
\begin{aligned}
    \int_{\Sigma}\rho f^2d\mu_h
    &\geq-2\xi\int_{\Sigma}\bigg(
    \operatorname{div}_h\bigg(
    \frac{\phi}{1-\kappa\xi\phi^2}\nabla^h\phi
    \bigg)
    -\frac{1+\kappa\xi\phi^2}{(1-\kappa\xi\phi^2)^2}
    |\nabla^h\phi|^2
    \bigg)f^2d\mu_h \\
    &\ge -2\xi\int_{\Sigma}
    \varepsilon\frac{\phi^2|\nabla^h f|^2}
    {1-\kappa\xi\phi^2}d\mu_h-2\xi\int_{\Sigma}
    \varepsilon^{-1}\frac{f^2|\nabla^h\phi|^2}
    {1-\kappa\xi\phi^2}d\mu_h \\
    &\quad +2\xi\int_{\Sigma}
    \frac{1+\kappa\xi\phi^2}{(1-\kappa\xi\phi^2)^2}
    |\nabla^h\phi|^2f^2d\mu_h.
    \label{eq:IntegratedMuLowerBoundNew}
\end{aligned}
\end{equation}
Here, we have integrated the first term, and then used Young's inequality, 
\be
\label{eqn:young}
a^ib_i\geq -\frac{\varepsilon a^2}{2}-\frac{b^2}{2\varepsilon}
\ee
in the last step with $a^i=2\phi \nabla^i(f)$ and $b^i = 2f\nabla^i(\phi)$, hence $a^2=4\phi^2(df)^2$ and $b^2=4f^2(\nabla\phi)^2$, for any $\varepsilon>0$.  

Let $\varepsilon = (1-\kappa\xi\phi^2)/(1+\kappa\xi\phi^2)$.
From here, we shall now assume a specific decay property of $\phi$. We shall assume that outside of the compact set, $\Omega$, we have
\begin{equation}
    |\phi|=O_1(|x|^{-q-\delta})   \,.
\end{equation}
Then
\begin{equation}
\begin{aligned}
    \int_{\Sigma}\rho f^2d\mu_h
    &\ge -2\xi\int_{\Sigma}
    \frac{\phi^2}
    {1+\kappa\xi\phi^2} |\nabla^h f|^2d\mu_h\\ 
    &\ge -2\xi \|\phi\|_{L^\infty_{-q-\delta}}^2  \int_{\Sigma}
    {|\nabla^h f|^2 r^{-2q-2\delta}}
    d\mu_h\\
    & = -2\xi \|\phi\|_{L^\infty_{-q-\delta}}^2  \|df\|^2_{L^2_{\delta-1}} \,.
\end{aligned}
\end{equation}

Using $\rho=\frac{\tilde{R}}{2\kappa}$ we have
\be
\frac{1}{2\kappa} \int_\Sigma \tilde{R} \,  f^2 \, d\mu_h 
\ge -  C_1 \, \| df \|^2_{L^2_{\delta-1}} \,, \quad \text{with} \quad C_1 = 2\xi \|\phi\|_{L^\infty_{-q-\delta}}^2 \,.
\ee

This bound does immediately meet the requirements of \Cref{Riemannian Positive Mass Result}, where we require $C_1<\frac{2}{\kappa}$ and so $\|\phi\|_{L^\infty_{-q-\delta}}^2<1/(\xi \kappa)$.

Therefore, we have

\begin{corollary}
Let $(M, g, \phi)$ be a solution to the classical Einstein–Klein–Gordon equation in $n+1$-dimensions with coupling constant $\xi \in [0,1/4]$. Suppose that $(M, g)$  includes a $n$-dimensional spin asymptotically flat time-symmetric initial data set $(\Sigma, h)$. If $\phi = O_1(|x|^{-q-\delta})\,$ and $\|\phi\|_{L^\infty_{-q-\delta}}< (\kappa\xi)^{-\frac{1}{2}}$ on $(\Sigma, h)$, then
\be
E \geq 0 \,,
\ee
where $E$ is the ADM energy of $\Sigma$.
\end{corollary}

\subsection{A non-time-symmetric initial data slice for the non-minimally coupled scalar field}

Now we consider the non-minimally coupled scalar field again, but for a non-time symmetric slice, thus we no longer have $J=0$ or $\mathcal{K}_{ij}=0$. As in the time symmetric case we assume everywhere
\begin{equation}
\label{Eqn:PhiL^InftyNorm}
    \|\phi\|_{L^\infty}<\frac{1}{\sqrt{\kappa\xi}}\,.
\end{equation}

Using again the energy momentum tensor from Eq.~\eqref{Energy Momentum Tensor}, we find the energy density 
\begin{align}
\label{eqn:munonsym}
(1 - \kappa \xi \phi^2) \rho
={}&
\frac{1}{2} \dot\phi^2
+ \frac{1}{2}(1 - 4\xi) (\nabla\phi)^2
+ \frac{1}{2}(1 - 4\xi)\bigl(m^2\phi^2 + \xi R\phi^2\bigr)
\notag\\[0.5ex]
&\quad
- 2\xi \phi\, n^\mu n^\nu \nabla_\mu\nabla_\nu \phi
- \frac{\xi}{2} R \phi^2 \,,
\end{align}
where we used Eq.~\eqref{eqn:riemmanexp}.

Using the field equation Eq.~\eqref{eqn:eom} and defining
\be
\Delta_h \phi=h^{\mu\nu}\nabla_\mu\nabla_\nu \phi-K\dot\phi\,, \quad \text{where} \quad  K:= \mathcal{K}_i^{\ i} 
\ee
we have
\begin{equation}
    -2\xi \phi n^\mu n^\nu\nabla_\mu\nabla_\nu\phi = 2\xi(m^2+\xi R)\phi^2 -2\xi\phi\Delta_h\phi -2\xi\phi K\dot\phi \,.
\end{equation}
Then the mass terms combine while the curvature terms cancel exactly
\begin{align}
(1 - \kappa \xi \phi^2) \rho
={}& \frac{1}{2} \dot\phi^2
- 2\xi K \phi \dot\phi
+ \frac{1}{2}(1 - 4\xi) (\nabla\phi)^2
+ \frac{1}{2} m^2\phi^2
- 2\xi \phi \Delta_h\phi \,.
\end{align}
Using that $\frac{1}{2} \dot\phi^2 - 2 \xi \phi K\dot\phi = \frac{1}{2} (\dot\phi-2\xi  \phi K )^2 - 2\xi^2  \phi^2 K^2$, then
\begin{align}
(1 - \kappa \xi \phi^2) \rho
={}& \frac{1}{2}\bigl(\dot\phi - 2\xi K\phi\bigr)^2
+ \frac{1}{2}(1 - 4\xi) (\nabla\phi)^2
+ \frac{1}{2} m^2\phi^2
\notag\\[0.5ex]
&\quad
- 2\xi^2 K^2 \phi^2
- 2\xi \phi \Delta_h\phi \,.
\end{align}
So for $\xi \in[0,1/4]$
\begin{equation}
\label{eqn:rhononsym}
(1 - \kappa \xi \phi^2) \rho  \geq  - 2\xi^2 \phi^2 K^2 - 2\xi \phi \Delta_h\phi \,.
\end{equation}

Since we consider the case of a non-symmetric initial data set, we need an expression for the spacelike vector $J_i$. We have
\begin{equation}
    J_i := n^\mu h^\nu_{\ i} T_{\mu\nu} = (1-2\xi)(\nabla_\mu\phi)(\nabla_\nu\phi)n^\mu h^\nu_{\ i}-2\xi \phi \nabla_\mu \nabla_\nu \phi \ n^\mu h^\nu_{\ i} +\xi\phi^2R_{\mu\nu}n^\mu h^\nu _{\ i}.
\end{equation}
This can be further simplified via the Einstein equations by noting that $R_{\mu\nu}n^\mu h^\nu_{ \ i} = \kappa T_{\mu\nu}n^\mu h^\nu _{\ i} = \kappa J_i$, and so after rearranging we obtain
\begin{equation}
    (1-\kappa\xi \phi^2)J_i = (1-2\xi)\dot\phi \nabla_i\phi-2\xi \phi \nabla_\mu \nabla_\nu \phi \ n^\mu h^\nu_{\ i} \,.
    \label{J_i Equation}
\end{equation}
We can decompose the final term in Eq.~\eqref{J_i Equation}, into space and time derivatives as 
\be
n^\mu h^\nu _{\ i}\nabla_\mu \nabla_\nu \phi = \nabla_i\dot\phi - \mathcal{K}_i^{\ j}\nabla_j \phi \,,
\ee
and so
\begin{equation}
    (1-\kappa\xi \phi^2)J_i = (1-2\xi)\dot\phi \nabla_i\phi -2\xi\phi \nabla_i\dot\phi +2\xi\phi \mathcal{K}_i^{\ j}\nabla_j \phi.
\end{equation}
Since we need an expression for $|J|$ we use the triangle inequality to write 
\begin{equation}
\label{eqn:Jnonsym}
\begin{aligned}
(1-\kappa\xi\phi^2) |J|
 \leq &
(1-2\xi) |\dot\phi| |\nabla \phi|
 + 
2\xi \,|\phi| |V| ,
\qquad
V_i := \nabla_i\dot\phi - \mathcal{K}_i^{\ j}\nabla_j\phi \,.
\end{aligned}
\end{equation}
Combining Eqs.~\eqref{eqn:rhononsym} and \eqref{eqn:Jnonsym} we have 
\begin{equation}
(1-\kappa\xi\phi^2)\bigl(\rho-|J|\bigr)
 \ge 
-2\xi \phi \Delta_h\phi
- 2\xi^2K^2\phi^2
- (1-2\xi) |\dot\phi| |\nabla\phi|
- 2 \xi \,|\phi| |V| .
\end{equation}
Now we divide by $(1-\kappa\xi\phi^2)>0$ and integrate both sides against a test function $f \in C^\infty_c(\Sigma)$ to obtain
\bea
\label{eqn:boundinter}
    \int_\Sigma (\rho-|J|)f^2d\mu_h &\ge & -2\int_\Sigma \frac{f^2}{(1-\kappa\xi\phi^2)}\bigg\{\xi \phi \Delta_h\phi
+ \xi^2 K^2\phi^2+ \left(\frac{1}{2}-\xi\right) |\dot\phi| |\nabla\phi| \nonumber \\
&& \qquad \qquad \qquad \qquad  + \xi |\phi| |V| \bigg\}d\mu_h \,. 
\eea

To bound the terms of Eq.~\eqref{eqn:boundinter} we begin by imposing bounds on $\phi$ and its derivatives. Motivated by asymptotic flatness conditions on the scalar field, we shall impose bounds on $\phi, \nabla\phi$ and $\nabla\dot \phi$ such that,
\begin{equation}\label{eqn:DecayingPhiUB}
    \phi=O_1(|x|^{-q-\delta}) \,  \text{ and }\dot{\phi}=O_1(|x|^{-q-1-\delta})    \, \text{ on } \Sigma .
\end{equation}
Now we can bound the integrand using the asymptotic flatness of the initial data set
\begin{align}
\xi^2& K^2\phi^2+ \left(\frac{1}{2}-\xi\right) |\dot\phi| |\nabla\phi| + \xi |\phi| |V|  \nonumber \\
&\leq \Big(\xi^2 \|K\|_{L^\infty_{-1}}^2 \|\phi\|_{-q-\delta}^2+\left(\frac{1}{2}-\xi\right) \|\dot\phi\|_{L^\infty_{-q-1-\delta}} \|\nabla \phi \|_{L^\infty_{-q-1-\delta}}  + \xi \|\phi\|_{L^\infty_{-q-\delta}} \|V\|_{L^\infty_{-q-2-\delta}} \Big) r^{-n-2\delta},
\end{align}
and we can bound
\begin{equation}
 \|V\|_{L^\infty_{-q-2-\delta}} \leq  \|\nabla \dot \phi\|_{L^\infty_{-q-2-\delta}} + \|K\|_{L^\infty_{-1}}  \|\nabla \phi\|_{L^\infty_{-q-1-\delta}},
\end{equation}
we can further simplify the bound by 
\begin{align}\label{eqn:Kterms}
\xi^2 K^2\phi^2&+ \left(\frac{1}{2}-\xi\right) |\dot\phi| |\nabla\phi|  + \xi |\phi| |V| 
\nonumber \\ 
&\leq  \frac{1}{4} \left( \left( 1 + 4\xi(n\xi+\frac{1}{2}) \|\mathcal{K}\|^2_{L^\infty_{-1}}\right) \|\phi\|_{W^{1,\infty}_{-q-\delta}}^2 + \|\dot \phi\|^2_{W^{1,\infty}_{-q-1-\delta}} \right) r^{-n-2\delta},
\end{align}
which can be used directly to bound this terms in the integral by the $L^2_\delta$ norm of $f$.

For the Laplacian we use the relevant computation from Sec~\ref{Time-Symmetric Bound} and so we have
\be
\label{eqn:laplaciand}
-2\xi \int_\Sigma 
    \phi \frac{\Delta_{h}\phi}{1 - \kappa\xi \phi^2}\, f^2\, d\mu_h \geq  -2\xi \|\phi\|_{L^\infty_{-q-\delta}}^2  \|df\|^2_{L^2_{\delta-1}} \,.
\ee

Combining Eqs.~\eqref{eqn:boundinter}, \eqref{eqn:Kterms} and \eqref{eqn:laplaciand} we get
\be
\label{eqn:clasbound}
\int_\Sigma (\rho-|J|)f^2d\mu_h \ge -C_0 \|f\|^2_{L^2_{\delta}}-C_1 \|df\|^2_{L_{\delta-1}^2} \,,
\ee
where 
\begin{equation}\label{eq:nontime-symmetric_C0}
    C_0 = \frac{\left( 1 + 4\xi(\xi n+\frac{1}{2}) \|\mathcal{K}\|^2_{L^\infty_{-1}}\right) \|\phi\|_{W^{1,\infty}_{-q-\delta}}^2 + \|\dot \phi\|^2_{W^{1,\infty}_{-q-1-\delta}} }{ 2 \left(1 - \kappa \xi \|\phi\|_{L^\infty}^2\right)} 
\end{equation}
and 
\begin{equation}\label{eq:nontime-symmetric_C1}
    C_1 = 2\xi \|\phi\|_{L^\infty_{-q-\delta}}^2 \,.
\end{equation}

We can then show that \Cref{Integrated DEC Positive Mass Theorem} is satisfied if we apply the following conditions on $C_0,C_1$
\begin{equation}
\begin{aligned}
    &\kappa C_P^2
    C_0 + \frac{\kappa}{2} C_1< 
    \bigg(
        \max\bigg\{
            \bigg(\frac{\mathcal{C_K}}{C_P}\bigg)^2,
           \mathcal{C}_{\mathrm{aff}}^2
        \bigg\}
    \bigg)^{-1} \,,
\end{aligned}
\label{eqn:Non-TimeSymmetricPhiBound1}
\end{equation}
and 
\begin{equation}
   \kappa C_0 \|1\|_{L_\delta^2}^2 <(1-\tilde\Gamma)\lambda_{\nabla},
       \label{eqn:Non-TimeSymmetricPhiBound2}
\end{equation}
where $\mathcal{C_{K}},C_P,\tilde \Gamma$ and $\mathcal{C}_{\mathrm{aff}}$ are defined in \Cref{Integrated DEC Positive Mass Theorem}. We now are ready to present the following Corollary of \Cref{Integrated DEC Positive Mass Theorem}.

\begin{corollary}
Let $(M, g, \phi)$ be a solution to the classical Einstein–Klein–Gordon equation in $n+1$-dimensions with coupling constant $\xi \in [0,1/4]$. Suppose that $(M, g)$  includes a $n$-dimensional spin asymptotically flat initial data set $(\Sigma, h, \mathcal{K})$. Let the field $\phi$ and its derivatives satisfy the bounds of \Cref{Eqn:PhiL^InftyNorm} and \Cref{eqn:DecayingPhiUB}. If the global bounds in \Cref{eqn:Non-TimeSymmetricPhiBound1,eqn:Non-TimeSymmetricPhiBound2} are satisfied, then
\be
E-|P|\ge 0 \,,
\ee
where $(E, P)$ is the ADM energy-momentum vector of $(\Sigma^n, h, \mathcal{K})$. 
\end{corollary}

\section{Application to quantum energy inequalities}
\label{Quantum Fields}

In the previous sections, we have considered classical fields that their energy density averaged over a compact spatial set can be bounded in terms of the spatial derivatives of a test function $F$. However, when considering quantum fields, integrals of the energy density over a spatial compact set do not generally admit a finite lower bound \cite{Fewster:2002ne}. Another way of seeing that is that due to the form of the stress-energy tensor as a QFT operator, bounds involving time derivatives appear in any expression of the expectation value of the energy density. 

In this section, we will follow \cite{Fewster:2018pey} and \cite{Fewster:2007ec} to find a quantum weak energy inequality over a worldvolume. Then the method is to control the time dependence so that the time integral is over the minimum possible time. This gives a QEI integrated over a compact set of the spatial hypersurface but the bound is dependent on the time average $t_0$. 

We should note here that it seems possible, following a self-consistent semiclassical approach, that if a quantum field generates an asymptotically flat spatial hypersurface, the spatial integral of the energy density can remain finite as only certain states are selected. This however, remains to be proven \footnote{See relevant discussion in Ref.~\cite{Hafemann:2025mjf}}. 

Here we will first derive the relevant worldvolume inequality and proceed to control the timelike dependence for a specific time duration.

\subsection{Derivation of the worldvolume quantum energy inequality}

For the minimally coupled free scalar field, the classical energy-momentum tensor is
\begin{equation}
    T_{\mu\nu} = (\nabla_\mu\phi)(\nabla_\nu\phi)-\frac{1}{2}g_{\mu\nu}(m^2\phi^2+(\nabla\phi)^2) 
    \,,
\end{equation}
which results in an energy density for a family of observers with velocity field a normalized timelike vector field $U^\mu U_\mu = -1$,
\begin{equation} 
\label{eqn:rhoclass}
\rho=T_{\mu\nu}U^\mu U^\nu = (U^\mu\nabla_\mu \phi) (U^\nu \nabla_\nu \phi)+\frac{1}{2}(m^2\phi^2+(\nabla\phi)^2)\,,
\end{equation}
where $(\nabla\phi)^2=(\nabla^\mu \phi) (\nabla_\mu \phi)$. 

To quantise this theory we follow the algebraic quantisation procedure. For more details on algebraic quantization and renormalisation of the stress tensor see Refs.~\cite{Khavkine:2014mta, Hollands:2004yh}. Here, we will assume the standard algebraic quantisation procedure on Minkowski and consider the energy density of Eq.~\eqref{eqn:rhoclass} as the observable of interest. The states we are considering are Hadamard states that have a known singularity structure \cite{Fewster:2018ltq}.

As a smeared quantum field Eq.~\eqref{eqn:rhoclass} is defined as 
\be
\rho(F)=T_{\mu \nu}((U^\mu U^\nu(F))=\nabla_\mu \Phi \nabla_\nu \Phi  \left((U^\mu U^\nu+\frac{1}{2}g^{\mu \nu})(F)\right)+\frac{1}{2}\Phi^2 m^2(F) \,,
\ee
where $F$ is test function of compact spacetime support. It is quadratic in terms of the smeared Wick polynomials $\Phi(F) \Phi(F)$ and $\nabla_\mu \Phi(F) \nabla_\nu \Phi(F)$. We are interested in bounding the expectation values of the energy density in state $\omega$ normal ordered relative to a reference Hadamard state $\omega_0$, 
\be
\langle \nord{\rho}_{\omega_0} (F) \rangle_{\omega}= \langle \rho (F) \rangle_{\omega}-\langle \rho (F)\rangle_{\omega_0} \,.
\ee

Ref.~\cite{Ford:1994bj} first derived the worldline QEI for the energy density for a Lorentzian test function and Ref.~\cite{Fewster:1998pu} for a general test function. Ref.~\cite{Fewster:2007ec} derived it for the non-minimally coupled scalar field. Here, we largely follow the derivation of Ref.~\cite{Fewster:2007ec} but for the minimally coupled scalar field. 

If we consider $\gamma$ a smooth timelike curve parametrized by proper time $\tau$ and $\{v_i\}$ a family of smooth vector fields on an open tubular neighborhood of $\gamma$, such that $v_0|_\gamma = \dot\gamma$, the expression for the minimally coupled scalar field is 
\be
\int\langle \nord{\rho}\rangle_\omega f(\tau)^2 d\tau \ge - \int_0^\infty \frac{d\alpha}{\pi} \varphi^* (\hat\rho W_0)(\bar{f}_\alpha, f_{\alpha}) \,,
\ee
where 
\begin{equation}
    \hat\rho := \frac{1}{2}\bigg(\nabla_{v_0}\otimes\nabla_{v_0}+m^2\mathbb{1}\otimes\mathbb{1}+\sum_{i=1}^{n}\nabla_{v_i}\otimes\nabla_{v_i}\bigg)\,,
    \label{eqn: EnergyDensityOperator}
\end{equation}
and $W_0$ is the two-point function of the reference state $\omega_0$. The test function $f$ here is only time dependent and $f_\alpha(\tau)=e^{i\alpha \tau} f(\tau)$, where $\alpha$ is a real parameter. Here $\varphi^*$ is the pullback of a smooth function to the timelike curve. The idea of deriving these inequalities is to separate the part dependent on the state of interest $\omega$ and show that is non-negative. 

Similar to this derivation is the one where the expectation value of the energy density is integrated over a worldvolume. The derivation of such an inequality was done for the effective energy density in Ref.~\cite{Fewster:2018pey}. 

Following Refs.~\cite{Fewster:2007rh,Fewster:2018pey}, we introduce the notion of a \emph{small sampling domain}. This is defined as an open subset $S$ of $(M,g)$ satisfying two conditions: first, it must lie within a globally hyperbolic convex normal neighbourhood of $M$; second, it must admit a single \emph{hyperbolic coordinate chart} $\{x^\mu\}$, by which we mean that $\partial/\partial x^0$ is future-pointing and timelike, and that there exists a constant $c>0$ such that
\be \label{eqn:speed}
c|u_0| \geq \sqrt{\sum_{j=1}^{n} u_j^2}
\ee
is satisfied by the components of every causal covector $u$ at every point of $S$. This condition amounts to requiring that the coordinate speed of light remains bounded. The hyperbolic chart $\{x^\mu\}$ is encoded by a map $\kappa: S \to \mathbb{R}^{n+1}$, with $\kappa(p) = (x^0(p), x^1(p), \ldots, x^{n}(p))$. Any function $F$ gives rise to a corresponding function $F_\kappa = F \circ \kappa^{-1}$ defined on the image $S_\kappa = \kappa(S)$.

The second requirement is partly satisfied if one integrates over all spacetime directions as we do here. Now let $F$ be a real valued test function compactly supported in the small sampling domain $S$. Let $U^\mu=e_0^\mu$ be a future-directed timelike unit vector field defined on a neighbourhood of the support of $F$. Applying the Gram-Schmidt process to the basis we obtain a smooth $n+1$-bein on this neighbourhood.

From Ref.~\cite{Fewster:2018pey} it is simple to extract the result for the energy density of an $(n+1)-$dimensional spacetime, as the energy density operator of Eq.~\eqref{eqn: EnergyDensityOperator} is symmetric and positive semi-definite. Then we can use Lemma 6 of Ref.~\cite{Fewster:2018pey} which gives
\begin{equation}
    \int\langle\nord{\rho}\rangle_{\omega} F(x)^2dvol_g\ge -\mathcal{Q}[F] :=-2\int_{\mathbb{R}^+\times\mathbb{R}^{n}}\frac{d^{n+1}\alpha}{(2\pi)^{n+1}}(\hat\rho W_0)(\bar{F}_\alpha, F_\alpha)  \,,
    \label{QEI Raw}
\end{equation}
where $F_\alpha=e^{i\alpha_\mu x^\mu}(g_\kappa(x))^{1/4} F_\kappa(x)$ and $g_\kappa$ is the determinant of the metric in coordinate chart $\kappa$.

To specify a reference two-point function $W_0$, we must first specify the spacetime background. As mentioned we are working on Minkowski spacetime so the natural choice is the Minkowski vacuum. This might seem trivial but for small curvature, it is shown in Ref.~\cite{Kontou:2014tha} that the leading order contribution is the Minkowski contribution. So this result is also giving us the dominant term for any curved background.

To apply the bound on Minkowski spacetime, we additionally require the vector field $U^\mu$
to be translationally invariant and then
choose an inertial coordinate system for which it is purely in the direction of $t$. We note that there is now no difference between $F$ and $F_{\kappa}$. The two-point function is 
\begin{equation}
    W_0(t,\mathbf{x},t',\textbf{y}) = \int e^{-ik_\mu(x^\mu-y^{\mu})}\frac{1}{2\omega(\textbf{k})}\frac{d^{n}\textbf{k}}{(2\pi)^{n}} \,,
\end{equation}
where $\omega(\mathbf{k})=-U^\mu k_\mu$. Then the resulting bound 
\begin{equation}
    \mathcal{Q}[F] =2\int_{\mathbb{R}^+\times\mathbb{R}^{n}}\frac{d^{n+1}\alpha}{(2\pi)^{n+1}}(\hat\rho W_0)(\bar{F}_\alpha, F_\alpha)=\int \frac{d^{n+1}\alpha}{(2\pi)^{n+1}}\int \frac{d^{n}\textbf{k}}{(2\pi)^{n}}\omega(\textbf{k})|\hat F(\alpha+k)|^2\,,
\end{equation}
where $\hat{F}$ is the Fourier transform of $F$ defined as 
\be
\hat{F}(k)=\int_{\mathbb{R}^{n+1}} d^{n+1} x e^{i k_\mu x^\mu} F(x) \,.
\ee
Following \cite{Fewster:2018pey} we make the change of variables
\be
u^\mu=\alpha^\mu+k^\mu\,, \qquad v=\omega(k) \,,
\ee
and perform the $v$ integration. Then the result is
\begin{equation}
    \mathcal{Q}[F] = \frac{S_{n-1}}{(2\pi)^{2n+1}}\int_m^\infty\int d^{n}\textbf{u} |\hat F(u)|^2u_0^{n+1}\bigg[\frac{1}{n+1}Q_{n+1,2}\left(\frac{u_0}{m}\right)\bigg],
\end{equation}
where $S_{n-1}$ is the surface area of the $n-1$ dimensional sphere and the $Q_{n+1,r}$ functions are defined by
\begin{equation}
    Q_{n+1,r}(y):= \frac{n+1+r-2}{y^{n+1+r-2}}\int_1^y dx(x^2-1)^{\frac{n-2}{2}}x^r.
\end{equation}
For $r=2, n\ge2$, the $Q_{n+1,r}$ function is bounded above by $1$, so we have
\begin{equation}
    \mathcal{Q}[F] \le\frac{S_{n-1}}{(2\pi)^{2n+1}}\int_0^\infty du_0\int d^{n}\textbf{u}|\hat F(u)|^2\frac{u_0^{n+1}}{n+1} \,.
\end{equation}
If the spacetime dimension is even, we can write the bound in position space
\begin{equation}
\label{eqn:qeibound}
    \mathcal{Q}[F] \le\frac{S_{n-1}}{2(n+1)(2\pi)^{n}}\int dvol_g|\partial_t^{(\frac{n+1}{2})}F(x)|^2 \,,
\end{equation}
where $(n+1)/2$ is the number of timelike derivatives. 

Finally, the worldvolume QEI in $n+1$ even spacetime dimensions in Minkowski spacetime is
\begin{equation}
    \int\langle\nord{\rho}\rangle_{\omega} F(x)^2dvol_g\ge -\frac{S_{n-1}}{2(n+1)(2\pi)^{n}}\int dvol_g|\partial_t^{(\frac{n+1}{2})}F(x)|^2.
     \label{Final QEI}
\end{equation}
For $n=3$ dimensions, we have
\begin{equation}
    \int \langle\nord{\rho}\rangle_{\omega} F(x)^2 dvol_g\ge - \frac{1}{16\pi^2}\int dvol_g|\ddot F(x)|^2\,.
\end{equation}
where the dots indicate timelike derivatives.

\subsection{Time averaged quantum energy inequality for an asymptotically flat initial hypersurface}

The condition presented in Eq.~\eqref{Final QEI} does not yet take the form of an integral over a spacelike hypersurface, as is required for the proof of \Cref{Integrated DEC Positive Mass Theorem}. Moreover, the presence of timelike derivatives prevents one from immediately integrating out the timelike dependence. In addition, the necessary decay conditions required to apply the result to \Cref{Integrated DEC Positive Mass Theorem} have not yet been established. Each of these obstacles is addressed in turn below.

First we note that the result of Eq.~\eqref{Final QEI} is derived for Minkowski spacetime. But as explained, it will be used as the dominant term for a curved spacetime approach. So now we are assuming we are in a curved spacetime $(M^{n+1},g)$. We will conjecture that in that spacetime a QEI inspired by Eq.~\eqref{Final QEI} holds. The support of this conjecture is in Ref.~\cite{Kontou:2014tha} where it was shown that the bound of the QEI is the Minkowski term and other terms that depend on the curvature and time derivatives of the test function. In the conjecture we incorporate these corrections in the new constants $C^i$.

\begin{conjecture}\label{Con:QuantumEnergyConjecture}
Consider the minimally coupled free quantum scalar field, on a Hadamard state $\omega$ and a globally hyperbolic spacetime $(M^{n+1},g)$. For each smooth future-directed unit timelike vector field $U$, there exist non-negative constants $C^i \geq 0$ such that
\begin{equation}
\label{eqn:conj}
    \int \langle \rho^{\text{ren}} \rangle_{\omega} F(x)^2 dvol_g\ge - \sum_{i=0}^N C^{i} \int dvol_g| D_U^i F(x)|^2\,\text{ for all }\, F \in C^\infty_c(M).
\end{equation}
\end{conjecture}

\begin{remark}
    Here the $\langle \rho^{\text{ren}} \rangle_{\omega}$ is the Hadamard renormalized expectation value of the energy density. The bound would then incorporate the renormalization ambiguities as in Ref.~\cite{Kontou:2014tha}.
\end{remark} 

Now we need to define coordinates for the spacetime. Let $\Sigma^n$ be a spacelike hypersurface in $M^{n+1}$. Let $\gamma$ be a unique future timelike geodesic with tangent vector field $U^\mu$ with initial conditions $\gamma(0)=\mathbf{x} \in \Sigma$ and $\dot{\gamma}(0)=\mathbf{n}_\mathbf{x}$ as the unit future-directed normal vector to $\Sigma$.  Let $[0,s^+(\x))$ denote the interval of definition of $\gamma$. Note that the future normal bundle of $\Sigma$ is of the form $N^+\Sigma =\{t\mathbf{n} :  (t,\x) \in [0,\infty)\times \Sigma \} \cong [0,\infty) \times \Sigma$. Let $\mathcal{I}^+:=\{(t,\x) \in [0,\infty) \times \Sigma : t\in [0,s^+(\x)) \}\subseteq [0,\infty)\times \Sigma $. The future exponential map $\exp_{\Sigma}^+:\mathcal{I}^+ \to M$ is defined as 
\begin{align}
    \exp_{\Sigma}^+(t,\x):=\exp_{\x}(t \mathbf{n}) \,.
\end{align}
Since $\Sigma$ is not necessarily compact, we assume that there exists a tubular neighborhood $\mathcal{D}^+ = [0,T] \times \Sigma \subset \mathcal{I}^+$ such that the future normal exponential map is a diffeomorphism with respect to its image  denoted by $\mathcal{M}^+$. 

Consider the diffeomorphism $\exp_{\Sigma}^+:\mathcal{D}^+ \to \mathcal{M}^+$. Then we can write $g(t,\x) = g(\exp_{\Sigma}^+(t,\x))$ and splitting of the metric in $\exp_{\Sigma}^+$-coordinates, i.e.
\begin{align}
    (\exp_{\Sigma}^+)^* g = -dt^2 + h_t,
\end{align}
where $h_t$ is the induced Riemannian metric on the slice $\Sigma_t = \{t\} \times \Sigma$. Moreover, the pullback measure on $\mathcal{I}^+$ of the volume measure $Vol_g$ on $M$ under this diffeomorphism is of the form
\begin{align}
    \mathcal{A} \, dt \otimes d\mu_h \,,
\end{align}
where $\mathcal{A}$ is the infinitesimal area element. 

In what follows, we assume that each slice $\Sigma_t$ for $t \in [0,T]$ induces an asymptotically flat initial data set $(\Sigma_t, h_t, \mathcal{K}_t)$. This condition is compatible to $\Sigma$ be in an asymptotically flat spacetime $(M^{n+1},g)$. We then select a test function $F \in C^\infty(\mathcal{M}^+)$ such that it can be written as a product of a time function $g_{t_0}(t)$ with support $t_0$ and a spatial function $f(\mathbf{x})$.
\be
(F \circ \exp_{\Sigma})=g_{t_0}(t)f(\mathbf{x}) \,,
\ee
where $f\in C^{\infty}_{c}(\Sigma)$ and the temporal component $g_{t_0} \in C^\infty([0, t_0])$ and $t_0 \in [0,T]$ is defined in the following way
\begin{equation}
    g_{t_0}(t) := \frac{1}{\sqrt{t_0}}g\bigg(\frac{t}{t_0}\bigg) \,,
\end{equation}
for some $g(t)$ with support in $[0,1]$, such that $\|g(t)\|_{L^2([0,1])} = 1$. 

We assume the semiclassical Einstein equation holds, meaning there is a state $\omega$ and a metric $g$ satisfying 
\be
\langle \rho^{\text{ren}} \rangle_{\omega} = \frac{1}{\kappa}G_{\mu\nu}U^\mu U^\nu.
\ee

Note that, by construction, $U^\mu$ is the future-directed unit normal vector field for each slice $\Sigma_t$, then $\langle \rho^{\text{ren}} \rangle$ is related to the energy density $\rho_t$ of $\Sigma_t$ via the above equation and \Cref{Energy Density}, more explicitly, we have
\be
\label{eqn:SEEgeom}
\langle \rho^{\text{ren}} \rangle_{\omega} = \frac{1}{\kappa}G_{\mu\nu}U^\mu U^\nu =\frac{1}{2 \kappa}\bigg(\tilde{R}_t  +(\tr_h \mathcal{K}_t)^2-|\mathcal{K}_t|^2\bigg)\equiv \rho_t \, \text{ on } \Sigma_t,
\ee
where $\tilde R_t$ and $\mathcal{K}_t$ denotes the scalar curvature and induced second fundamental form of the slice $\Sigma_t$. In exponential coordinates, we denote by $\rho(\mathbf{x},t)$ the smooth function defined by $\rho(t,\mathbf{x}) =  \rho_t(\exp_\Sigma^+(t,\bold{x}))$.

With the definition of the function $F$, the left hand side of Eq.~\eqref{eqn:conj} with Eq.~\eqref{eqn:SEEgeom} becomes
\be
 \int_{\mathcal{M}^+} \rho \circ (\exp_\Sigma^+)^{-1}  F(x)^2 dvol_g =  \int_0^{t_0} g_{t_0}(t)^2\int_\Sigma   f(\mathbf{x})^2 \rho(\mathbf{x},t) \mathcal{A}(\mathbf{x},t)  d\mu_h dt \,,
\label{eqn:DecomposedSpacetimeIntegral}
\ee
where the spacetime volume element is decomposed to $dvol_g = \mathcal{A}(\mathbf{x},t)dtd\mu_h$. In order to estimate $\rho(\mathbf{x},t) \mathcal{A}(\mathbf{x},t)$, we apply the fundamental theorem of calculus to obtain that
\begin{equation}
    \rho(\mathbf{x},t) \mathcal{A}(\mathbf{x},t) - \rho(\mathbf{x},0) \mathcal{A}(\mathbf{x},0)  = \int_0^t \partial_s (\rho(\mathbf{x},s) \mathcal{A}(\mathbf{x},s)) ds  .
\end{equation}
Combining the above equation with $ \mathcal{A}(\mathbf{x},0)  = 1$ yields
\begin{align*}
\int_0^{t_0} g_{t_0}(t)^2\int_\Sigma   f(\mathbf{x})^2 \rho(\mathbf{x},t) \mathcal{A}(\mathbf{x},t)  d\mu_h dt & =  \int_\Sigma   f(\mathbf{x})^2 \rho(\mathbf{x},0)  d\mu_h \\&+ \int_0^{t_0} g_{t_0}(t)^2\int_\Sigma   f(\mathbf{x})^2  \int_0^t \partial_s (\rho(\mathbf{x},s) \mathcal{A}(\mathbf{x},s))  ds d\mu_h dt \,.
\end{align*}
Define 
\be
C_{\rho,T} \colonequals \sup_{(\mathbf{x},t) \,\in \,\Sigma\times \left[0,T\right]}|\partial_s (\rho(\mathbf{x},s) \mathcal{A}(\mathbf{x},s))| \,,
\ee
which is finite for asymptotically flat spacetimes, then
\begin{align}
\int_0^{t_0} g_{t_0}(t)^2\int_\Sigma   f(\mathbf{x})^2 \rho(\mathbf{x},t) \mathcal{A}(\mathbf{x},t)  d\mu_h dt  \leq  \int_\Sigma   f(\mathbf{x})^2 \rho(\mathbf{x},0)  d\mu_h + t_0 C_{\rho,T} \int_\Sigma   f(\mathbf{x})^2 d\mu_h,
\end{align}
and we conclude that
\begin{align}
 \int_\Sigma   f(\mathbf{x})^2 \rho(\mathbf{x},0)  d\mu_h  \geq \int_{\mathcal{M}^+} \rho \circ (\exp_\Sigma^+)^{-1}  F(x)^2 dvol_g - t_0 C_{\rho,T} \int_\Sigma   f(\mathbf{x})^2 d\mu_h.
\end{align}

In exponential coordinates, the future-directed unit timelike vector field is given by $U^\mu=\partial_t$ and using the \Cref{Con:QuantumEnergyConjecture} and Eq.~\eqref{eqn:SEEgeom}
\begin{equation}
\begin{aligned}
    \int_{\mathcal{M}^+} \rho \circ (\exp_\Sigma^+)^{-1}  F(x)^2 dvol_g  & \geq -\sum_{i=0}^N C^i\int_{\mathcal{M}^+} d\mathrm{vol}_g\,
    |F^{(i)}(x)|^2\\
    &=-\sum_{i=0}^N C^i \int_0^{t_0} \int_\Sigma
    g^{(i)}_{t_0}(t)^2 \mathcal{A}(\mathbf{x},t)
    f(\mathbf{x})^2
    d\mu_hdt\\
    &\geq
    -\sum_{i=0}^N \frac{C^i \|g^{(i)} \|_{L^2}^2\mathcal{A}_{\max,T}}{ t_0^{2i} }
    \int_\Sigma f(\mathbf{x})^2
    d\mu_h \,,
\end{aligned}
\end{equation}
where $\mathcal{A}_{\max,T}$ is a finite bound in space and time such that 
\be
\mathcal{A}_{\max,T}:=\sup_{(\mathbf{x},t) \,\in \,\Sigma\times \left[0,T\right]}(\mathcal{A}(\mathbf{x},t)) \,,
\ee
and 
\begin{equation}
\|g^{(i)} \|^2_{L^2} :=\int_0^1 |g^{(i)} (s)|^2 ds \,,
\end{equation}
are numerical constants dependent on the test function.
\begin{remark}
The arbitrary upper and lower bounds on $\mathcal{A}(\mathbf{x},t)$ could be replaced by bounds derived by forward and backwards comparison results (see Ref.~\cite{Graf:2022mko}). For those, one needs additional pointwise lower bounds on the Ricci tensor and the mean normal curvature of the hypersurface $\Sigma$. 
\end{remark}

This leaves us with a final bound of the integral over the initial surface $\Sigma$
\begin{equation}
\begin{aligned}
 \int_\Sigma   f(\mathbf{x})^2 \rho(\mathbf{x},0)  d\mu_h  \geq -\widetilde{C}_{0,T,t_0}\int_\Sigma   f(\mathbf{x})^2 d\mu_h\, \text{ for all } f \in C^\infty_c(\Sigma)\,,
    \label{Eqn:FinalInteriorBound}
\end{aligned}
\end{equation}
where 
\begin{equation}\label{eq:def_C0Tt0}
    \widetilde{C}_{0,T, t_0} = \sum_{i=0}^N \frac{C^i \|g^{(i)} \|_{L^2}^2\mathcal{A}_{\max,T}}{ t_0^{2i}} + t_0 C_{\rho,T} \,.
\end{equation} 

In order to derive an averaged energy condition as in \Cref{Integrated DEC Positive Mass Theorem}, we have to replace the lower bound of Eq.~\eqref{Eqn:FinalInteriorBound} which is in terms of $\|f\|_{L^2}$ by $\|f\|_{L^2_{\delta}}$ for some $\delta>0$. 

Assume that $\rho_0=\rho(\mathbf{x},0) = O(r^{-n-2\delta})$ for some $\delta>0$, which is a condition slightly stronger than integrability. We can use the absence of derivative terms in the bound to stitch together different test functions. To do this, let $\chi_R \in C^\infty(\Sigma)$ be a sufficiently smooth bump function such that $\supp(\chi_R)=\Omega^\prime$, $0\leq \chi \leq 1$, and $\chi(x) r^{n+2\delta}(x)\leq 1$ in $\Omega^\prime$ with $\chi=1$ in $\Omega$, where $\Omega$ and $\Omega^\prime$ are given in \Cref{def:WeightedNormDef}. Then we can break down the following integral 
\begin{equation}
    \int_{\Sigma} \rho_0 f^2d\mu_{h}=\int_{\Omega^\prime}\rho_0\chi_R f^2d\mu_{h}+\int_{\Sigma\setminus \Omega} \rho_0(1-\chi_R) f^2d\mu_{h}\,,
\end{equation}
for $f \in C^\infty(\Sigma)$. Now we apply Eq.~\eqref{Eqn:FinalInteriorBound} to the first term as it is of compact support, and then apply the decay to the last term getting
\begin{equation}
\begin{aligned}
\int_{\Sigma} \rho_0  f^2 \, d\mu_{h}
\geq &
-\widetilde{C}_{0,T,t_0}
\|\sqrt{\chi_R} f\|_{L^2(\Omega^\prime)}^2-\|\rho_0 r^{n+2\delta}\|_{L^\infty(\Sigma\setminus\Omega)}
\int_{\Sigma\setminus\Omega}
\frac{(1-\chi_R)}{r^{n+2\delta}}f^2d\mu_{h}.
\end{aligned}
\end{equation}
Then, $0\leq \chi_R(x) r^{n+2\delta}(x)\leq 1$, and $r=1$ in $\Omega$, the integrands can be bounded above by $ f^2$, giving
\begin{equation}
\label{eqn:finalqeibound}
\begin{aligned}
\int_{\Sigma} \rho_0  f^2 \, d\mu_{h}
& \geq -\left(
\widetilde{C}_{0,T,t_0}+\|\rho_0 r^{n+2\delta}\|_{L^\infty(\Sigma\setminus\Omega)}\right)
\int_{\Sigma}
\frac{1}{r^{n+2\delta}}f^2d\mu_{h}\\
& \geq -\left(
\widetilde{C}_{0,T,t_0}+\|\rho_0 r^{n+2\delta}\|_{L^\infty(\Sigma\setminus\Omega)}\right)
\|f\|^2_{L^2_{\delta}}
\end{aligned}
\end{equation}
This is the required form of \Cref{Integrated DEC Positive Mass Theorem}, with $C_1=0$ and 
\begin{equation}
C_0=2\max\bigg(\widetilde{C}_{0,T,t_0},\|\rho_0r^{n+2\delta}\|_{L^\infty(\Sigma\setminus\Omega)}\bigg) \,.
\end{equation}
If this is to satisfy \Cref{Integrated DEC Positive Mass Theorem}, this places a bound on $C_0$.

\begin{theorem}
Assume that \Cref{Con:QuantumEnergyConjecture} holds and consider the minimally coupled free quantum scalar field, on a Hadamard state $\omega$ which constitutes a solution to the semiclassical Einstein equation along with a metric $g_{\mu \nu}$ of a globally hyperbolic spin manifold $M$. Assume a tubular region, of length $T>0$ of $n-$dimensional asymptotically flat initial data slices, $\Sigma_{t}$ with $\Sigma$ the initial data slice at $t=0$. Let $\Sigma$ have $|J|=0$ and $\rho=O(r^{-(n+2\delta)})$. Then, if there exists $t_0 \in (0,T]$ such that 
\begin{equation}
2\max\bigg(\tilde{C}_{0,T,t_0},\|\rho_0r^{n+2\delta}\|_{L^\infty(\Sigma\setminus\Omega)}\bigg)<\frac{1}{\kappa}\bigg(\frac{\|1\|_{L^2_\delta}^2}{\lambda_{\nabla}}+ C_P^2\max\left\{ \left(\frac{\mathcal{C}_{\mathcal{K}}}{C_P}\right)^2, \mathcal{C}^2_{\mathrm{aff}}\right\}\bigg)^{-1}
\end{equation}
holds, where $\widetilde{C}_{0,T,t_0}$ is given by \Cref{eq:def_C0Tt0}, \Cref{Integrated DEC Positive Mass Theorem} is satisfied for $\Sigma$ and therefore
\begin{equation}
    E\ge |P|.
\end{equation}
\end{theorem}

\begin{remark}
We note that the bound of Eq.~\eqref{eqn:finalqeibound} becomes trivial if 
\be
\label{eqn:comparison}
\tilde{C}_{0,T,t_0} < \|\rho_0r^{n+2\delta}\|_{L^\infty(\Sigma\setminus\Omega)} \,.
\ee
In this case the theorem is just connecting the $\rho$ of the hypersurface $\Sigma$ to its ADM energy. However, the information from the quantum field is still present as the left hand side of Eq.~\eqref{eqn:comparison} is quantifying the contribution of the quantum field within the compactly supported set. Then the statement is the following: the negative energy allowed by the quantum field is smaller than the negative $\rho_0$ allowed outside the compact set. So we still have a theorem incorporating the quantum field contribution. 

We also note that the condition of Eq.~\eqref{eqn:finalqeibound}, since it does not have any spacelike derivatives, implies a pointwise condition. However, this condition is weaker than the DEC as the lower bound is negative. 
\end{remark}

\section{Discussion}
\label{sec:discussion}
In this work, we established a generalization of the positive energy theorem in which the pointwise dominant energy condition (DEC) is replaced by an averaged dominant energy inequality. The main result shows that, under suitable bounds on the constants appearing in the averaged inequality, the Dirac–Witten operator remains an isomorphism and the ADM energy-momentum satisfies $E\geq |P|$. The argument therefore demonstrates that pointwise positivity of the local energy density is not necessary for positivity of the total gravitational energy.

We then demonstrated that this averaged condition is satisfied by physically relevant matter models that violate the pointwise DEC. For the classical non-minimally coupled scalar field with sufficient asymptotic decay, we derived explicit bounds on the maximum values of the field, its spatial gradient, its time derivative and the extrinsic curvature of the hypersurface. These bounds constitute restrictions on the amplitude of the scalar field $\phi$, that are compatible with the non-minimal coupling being able to violate the DEC while the averaged condition still holds. In the time symmetric case, this only required a bound on the maximum value of the field. For the minimally coupled quantum scalar field, we showed that a worldvolume quantum energy inequality\footnote{Here the form of the QEI is conjectured for curved spacetimes.}, reduces, after a choice of time-averaging profile supported on a timescale $t_0$, to a bound of the required form on a spacelike slice. 

Several aspects of the construction remain open and require further investigation. The fact that there does not exist a lower bound of the integrated energy density on a strictly spacelike compact hypersurface for quantum fields weakens the result. One natural path for improvement is the use of segment inequality techniques, which have been employed successfully in the context of singularity theorems \cite{Graf:2022mko}. These techniques enable the derivation of timelike or spacelike integral estimates from worldvolume inequalities, supplemented by an additional pointwise condition that may admit a large negative lower bound. 

A second limitation concerns the asymptotic behavior of the field. In both examples considered, we found it necessary to impose decay conditions on the field values at infinity. While physically reasonable, these assumptions are not derived from the internal consistency of the spacetime geometry, but rather imposed externally. Placing these conditions on a firmer footing, either by deriving them from self-consistency arguments or by identifying the precise geometric conditions under which they can be relaxed, would substantially strengthen the robustness of the resulting inequalities.

The current energy condition is restricted to terms that contain only the weighted $L^2-$norm of a test function $f(x)$ and its first derivative. Therefore, any classical or quantum field that admitted a lower bound with higher order spatial derivatives would not be applicable to this theorem. The examples used here also only consider a scalar field, so it would be interesting to see if the same would hold for more complex field types. Quantum energy inequalities for Dirac and spin-one fields have been derived see e.g. \cite{Dawson:2006py} and \cite{Fewster:2003ey}.

Our results do suggest that averaged energy conditions of the type introduced here provide a robust and physically motivated replacement for the pointwise DEC across a range of settings: classical non-minimal couplings, semiclassical gravity, and potentially other effective or modified theories in which pointwise positivity fails.

\begin{acknowledgments}
The authors would like to thank the mathematical physics group at the University of York for useful comments on the manuscript. EH acknowledges support from the Deutsche Forschungsgemeinschaft (DFG, German Research Foundation) under Germany’s Excellence Strategy – EXC 2121 ``Quantum Universe'' – 390833306 and from the STARS project ``DEFORM'' of the University of Padua. JP gratefully acknowledges the Martingale Foundation for financial support through the Martingale Scholarship.
\end{acknowledgments}

\bigskip

\noindent
\textbf{AI Disclosure}: During the final stage of the preparation, AI-models were used for linguistic editing, identifying mathematical inaccuracies and potentially missing literature. All mathematical statements and proofs were designed and verified independently by the authors, including the review and assessment of relevant literature.

\newpage
\appendix
\addcontentsline{toc}{section}{Appendices}

\section{Poincaré-type inequalities for spinors}
\label{app:proofoflemma}
\begin{lemma}\label{lemma:BoundConnections}
    Let $(\Sigma^n, h, \mathcal{K})$ be an asymptotically flat spin initial data set, and let $q=\frac{n-2}{2}$. Let $\tilde{\nabla}$ and $\nabla$ be the Riemannian spin connection and the induced spacetime spin connection on $\Sigma$, respectively. Then, there exists a constant $\mathcal{C_K}$ such that for all $\phi \in W^{1,2}_{-q}$, we have
\begin{equation}\label{eq:CompConnections}
    \|\phi\|^2_{L^2_{-q}}\le  C_P^2\|\tilde\nabla\phi\|^2_{L^2} \le \mathcal{C_K}^2 \|\nabla\phi\|^2_{L^2},
\end{equation}
where $C_P$ is the Poincaré constant Eq.~\eqref{eq:PIneqSpin}.
\end{lemma}
\begin{proof}
    The proof follows \cite[Lemmas 5.4 and 5.5]{ParkerTaubes1982} together with other results therein. For completeness and to provide explicit control over the constants, we restate the proof here.

    If $\mathcal{K}_{ij}=0$, both connections agree and $\mathcal{C_K}=C_P$. Therefore, assume that $\mathcal{K}_{ij}\neq 0$. For this case, we consider splitting the spinor $\phi \in W^{1,2}_{-q}$ in the following way
    \begin{equation}
        \phi = (1-\beta)\phi +\beta\phi := \phi_{\text{int}}+\phi_{\text{ext}},
    \end{equation}
    where we have identified $\phi_{\text{int}}:= (1-\beta)\phi$ and $\phi_{\text{ext}}:=\beta\phi$, with $\beta=\beta_{R'}$ being a cut-off function such that $0\le\beta\le 1$, $\beta = 0$ on a large ball $B_{R'}$, where $R'>1$, and $\beta = 1$ outside a ball $B_{2R'}$. Define $\mathcal{E}_{R'} = \Sigma \setminus B_{R'}$. Therefore, from this definition we note that the $L^2$ norm of $\nabla\phi$ takes the form
    \begin{align}
        \|\nabla\phi\|^2_{L^2} & = \|\nabla \phi_{\text{int}}\|^2_{L^2}+\|\nabla\phi_{\text{ext}}\|^2_{L^2}+2\langle\nabla\phi_{\text{int}},\nabla\phi_{\text{ext}}\rangle \nonumber \\  &\geq  \frac{1}{2}\|\nabla \phi_{\text{int}}\|_{L^2}^2+\|\nabla\phi_{\text{ext}}\|^2_{L^2}-2\|\nabla \phi_{\text{ext}}\|_{L^2}^2,
        \label{Splitting Phi Equation}
    \end{align}
    where we have used a form of Young's inequality on the inner product
    \begin{equation}
    2\langle\nabla\phi_{\text{int}},\nabla\phi_{\text{ext}}\rangle_{L^2} \ge -\varepsilon\|\nabla\phi_{\text{int}}\|^2_{L^2}-\varepsilon^{-1}\|\nabla\phi_{\text{ext}}\|^2_{L^2}
    \end{equation}
    with $\varepsilon=\frac{1}{2}$. Before simplifying this, we note that the decomposition of $\phi$ in this way allows us to identify that $\nabla\phi_{\text{ext}} = d\beta\cdot\phi + \beta\cdot \nabla \phi$, where $d\beta=0$ in $B_{R'}$ and $|d\beta|\le cr^{-1}$ in $\mathcal{E}_{R'}$. Therefore, 
    \begin{align}
    \|\nabla\phi_{\text{ext}}\|^2_{L^2(\Sigma)} \leq 
        &
        \int_{\mathcal{E}_{R'}}
        |\beta\nabla\phi+\phi\cdot d\beta|^2
        d\mu_h \le
        \int_{\mathcal{E}_{R'}}
        \left(
            2|\beta\nabla\phi|^2
            +
            2|d\beta\cdot\phi|^2
        \right)
        d\mu_h
        \nonumber\\
        &\le
        \int_{\mathcal{E}_{R'}}
        \left(
            2|\nabla\phi|^2
            +
            2c^2|r^{-1}\phi|^2
        \right)
        d\mu_h \le
        2\|\nabla\phi\|^2_{L^2(\Sigma)}
        +
        2c^2
        \|r^{-1}\phi\|^2_{L^2(\mathcal{E}_{R'})}.
        \label{phi_ext bound}
    \end{align}
    where we have used Young's inequality in the first inequality and the fact that $\|\nabla\phi\|^2_{L^2(\mathcal{E}_{R'})}\le \|\nabla\phi\|^2_{L^2(\Sigma)}$ in the last inequality. In what follows, we show that the second term can be simplified by using a series of inequalities of the form
    \begin{equation}
    \|r^{-1}\phi\|^2_{L^2(\mathcal{E}_{R'})}= \|\phi\|^2_{L^2_{-q}(\mathcal{E}_{R'})}\le 5\|\tilde\nabla\phi\|^2_{L^2(\mathcal{E}_{R'})}\le 5 C_1(\mathcal{K},R')\|\nabla\phi\|^2_{L^2(\mathcal{E}_{R'})},
        \label{Parker Inequality Chain}
    \end{equation}
    for $R'$ sufficiently large. 

    By a continuity argument, it is sufficient to prove it for compactly supported smooth spinors. To see this, we have for a $\phi \in C^\infty_0$, using Hardy's inequality for $L^p$-spaces, we have
    \begin{equation}\label{eq:HardyEstimate}
    \int_{\mathcal{E}_{R'}} r^{-2}|\phi|^2d\mu_\delta \le \frac{4}{(n-2)^2}\int_{\mathcal{E}_{R'}}|d|\phi||^2 d\mu_\delta \le 4\int_{\mathcal{E}_{R'}}|\tilde \nabla\phi|^2d\mu_\delta,
    \end{equation}
    where $d\mu_\delta$ is the Euclidean measure, along with Kato's inequality $|d|\phi||^2\le |\tilde\nabla\phi|^2$. Replacing the volume measure $d\mu_\delta$ by $d\mu_h$ in \Cref{eq:HardyEstimate}, we obtain
    \begin{equation}
    \|\phi\|_{L^2_{-q}(\mathcal{E}_{R'})}^2= \| r^{-1} \phi\|_{L^2(\mathcal{E}_{R'})}^2 \le  5\| \tilde{\nabla} \phi\|_{L^2(\mathcal{E}_{R'})}^2
    \end{equation}
    which can be done since $h_{ij} - \delta_{ij} = O(r^{-\tau})$ in the asymptotic end and $\tau>(n-2)/2$. Furthermore, we can see by Eq.~\eqref{eqn:conhyper} that 
    \begin{equation}
        |\nabla\phi|^2\ge\frac{1}{2}|\tilde\nabla\phi|^2-\frac{1}{4}|\mathcal{K}\phi|^2 \,,
    \end{equation}
    or alternatively in the asymptotic region
    \begin{equation} \|\nabla\phi\|^2_{L^2(\mathcal{E}_{R'})}\ge \frac{1}{2}\|\tilde\nabla\phi\|^2_{L^2(\mathcal{E}_{R'})}-\frac{1}{4}\|\mathcal{K}\phi\|^2_{L^2(\mathcal{E}_{R'})}.
    \end{equation}

    Due to the decay of $\mathcal{K} = O(r^{-1-\tau})$, where $\tau>(n-2)/2$, in the asymptotic region, then $\|\mathcal{K}\|_{L^\infty_{-\tau-1}}$ is finite. Therefore, we have

    \begin{equation}
        \|\nabla\phi\|^2_{L^2(\mathcal{E}_{R'})}\ge \frac{1}{2}\|\tilde\nabla\phi\|^2_{L^2(\mathcal{E}_{R'})}-\frac{\|\mathcal{K}\|_{L^\infty_{-\tau-1}}^2}{4R'^{2\tau}}\|r^{-1}\phi\|^2_{L^2(\mathcal{E}_{R'})}\ge \bigg(\frac{1}{2}-\frac{5\|\mathcal{K}\|_{L^\infty_{-\tau-1}}^2}{4 R'^{2\tau}}\bigg)\|\tilde\nabla\phi\|^2_{L^2(\mathcal{E}_{R'})},
    \end{equation}
    where the coefficient of $\|\tilde\nabla\phi\|^2$ is positive for sufficiently large $R'$, and so we identify
    \begin{equation}
        C_1(\mathcal{K},R'):= \frac{4}{2-5\|\mathcal{K}\|_{L^\infty_{-\tau-1}}^2R'^{-2\tau}},
    \end{equation}
    which concludes the proof of Eq.~\eqref{Parker Inequality Chain}.

    We can also apply the inequality chain in Eq.~\eqref{Parker Inequality Chain} to $\beta\phi=\phi_{\text{ext}}$, since $\supp \phi_{\text{ext}} \subset \mathcal{E}_{R'}$, obtaining
    \begin{equation}
        \|\phi_{\text{ext}}\|^2_{L^2_{-q}}\le 5\|\tilde \nabla\phi_{\text{ext}}\|^2_{L^2}\le 5C_1(\mathcal{K},R')\|\nabla\phi_{\text{ext}}\|^2_{L^2}.
        \label{Ext Parker Inequality Chain}
    \end{equation}
    Thus, we have from Eq.~\eqref{phi_ext bound}
    \begin{equation}
    \|\nabla\phi_{\text{ext}}\|^2_{L^2}\le 2\|\nabla\phi\|^2_{L^2}+10 c^2 C_1(\mathcal{K},R')\|\nabla\phi\|^2_{L^2}:=C_2(\mathcal{K},R')\|\nabla\phi\|^2_{L^2}.
    \end{equation}
    Therefore, we can rearrange Eq.~\eqref{Splitting Phi Equation} to obtain
    \begin{equation}  (1+ 2 C_2(\mathcal{K},R'))\|\nabla\phi\|^2_{L^2}\ge \frac{1}{2}\|\nabla\phi_{\text{int}}\|^2_{L^2} + \|\nabla\phi_{\text{ext}}\|^2_{L^2}.
        \label{Rearranged phi Equation}
    \end{equation}

    At the same time, we can use the inequalities in Eq.~\eqref{Ext Parker Inequality Chain} to bound the second term on the right-hand side of \Cref{Rearranged phi Equation}, in which we see
    \begin{equation}   (1+2C_2(\mathcal{K},R'))\|\nabla\phi\|^2_{L^2}\ge \frac{1}{2}\|\nabla\phi_{\text{int}}\|^2_{L^2}+\frac{1}{C_1(\mathcal{K},R')}\|\tilde\nabla\phi_{\text{ext}}\|^2_{L^2}.
    \end{equation}

    Finally, note that $\phi_{\text{int}}$ is compactly supported, and the bilinear form $(\psi, \phi) \to \langle \nabla \psi, \nabla \phi\rangle$ is positive definite since there are no parallel spinors that vanish identically outside a compact set, in particular it holds for $\lim_{x \to \infty}\psi(x)=0$ along any path in the asymptotic end (see \cite[Lemma 4.3]{ParkerTaubes1982}). From standard elliptic theory, we obtain that there exists a $\phi$-independent constant $C_3(R')$ such that
    \begin{equation}
    \|\phi_{\text{int}}\|^2_{L^2}\le C_3(R')\|\nabla\phi_{\text{int}}\|^2_{L^2}.
    \end{equation}
    We can then again use Eq.~\eqref{eqn:conhyper} to obtain the following inequality on $\nabla\phi_{\text{int}}$ 
    \begin{align}   
    \label{eqn:ineq1}
    \|\nabla\phi_{\text{int}}\|^2_{L^2}
        &\ge \frac{1}{2}\|\tilde\nabla\phi_{\text{int}}\|^2_{L^2}
        - \frac{1}{4}\|\mathcal{K}\phi_{\text{int}}\|^2_{L^2} \nonumber \\
        &\ge \frac{1}{2}\|\tilde\nabla\phi_{\text{int}}\|^2_{L^2}
        - \frac{1}{4}\|\mathcal{K}\|^2_{L^\infty_{-\tau-1}}
        \|\phi_{\text{int}}\|^2_{L^2} \\
        &\ge \frac{1}{2}\|\tilde\nabla\phi_{\text{int}}\|^2_{L^2}
        - \frac{C_3(R')}{4}\|\mathcal{K}\|^2_{L^\infty_{-\tau-1}} \|\nabla\phi_{\text{int}}\|^2_{L^2}\nonumber.
    \end{align}
    After rearranging, this becomes
    \begin{equation}
    \label{eqn:ineq2}
    \|\nabla\phi_{\text{int}}\|^2_{L^2}\ge \frac{2}{4+C_3(R')\|\mathcal{K}\|^2_{L^\infty_{-\tau-1}}}\|\tilde\nabla\phi_{\text{int}}\|^2_{L^2}:=C_4(\mathcal{K}, R')\|\tilde\nabla\phi_{\text{int}}\|^2_{L^2}.
    \end{equation}
    Suppressing the $\mathcal{K}$ and $R$ dependence of the constants, we can combine inequalities 
   Eq.~\eqref{eqn:ineq2} with Eq.~\eqref{Rearranged phi Equation} to yield
    \begin{equation} (1+2C_2)C_1\|\nabla\phi\|_{L^2}^2\ge C_5\bigg(\frac{1}{2}\|\tilde\nabla\phi_{\text{int}}\|_{L^2}^2+\|\tilde\nabla\phi_{\text{ext}}\|_{L^2}^2\bigg)
    \label{Desired Phi relation}
    \end{equation}
    where we have defined a new constant $C_5:=\min(C_1C_4,1)$.

    Finally, to tie all these together, we can obtain a similar inequality to Eq.~\eqref{Splitting Phi Equation} for $\tilde\nabla\phi$, but this time for an upper bound. Specifically, we have
    \begin{equation}
    \|\tilde\nabla\phi\|^2_{L^2} = \|\tilde\nabla\phi_{\text{int}}+\tilde\nabla\phi_{\text{ext}}\|^2_{L^2}\le 3 \left(\frac{1}{2} \|\tilde\nabla\phi_{\text{int}}\|^2_{L^2}+ \|\tilde\nabla\phi_{\text{ext}}\|^2_{L^2}\right),
    \end{equation}
    where we have used Young's inequality with $\varepsilon=1/2$. Then this inequality yields
    \begin{equation}   
   3 (1+2C_2)C_1\|\nabla\phi\|_{L^2}^2\ge C_5\|\tilde\nabla\phi\|^2_{L^2} \ge \frac{C_5}{C_P^2}\|\phi\|^2_{L^2_{-q}},
        \label{Nearly Desired Inequality Chain}
    \end{equation}
    where we have applied the Poincaré inequality Eq.~\eqref{eq:PoincareConstantMfdmin}. Therefore, if we multiply Eq.~\eqref{Nearly Desired Inequality Chain} by $C_P^2/C_5$, we have
    \begin{equation} \label{eq:PoincareIneqProof}
        \mathcal{C}_{\mathcal{K}}^2(\mathcal{K}, R')\|\nabla\phi\|^2_{L^2}\ge C_P^2\|\tilde\nabla\phi\|^2_{L^2}\ge \|\phi\|^2_{L^2_{-q}},
    \end{equation}
    where we defined
    \begin{equation}
        \mathcal{C}_{\mathcal{K}}^2(\mathcal{K}, R'):=\frac{3C_P^2(1+2 C_2(\mathcal{K}, R'))C_1(\mathcal{K}, R')}{C_5(\mathcal{K}, R')} \,.
    \end{equation}

    The preceding computations explicitly use a fixed, sufficiently large $R'$ to establish the existence of a finite, nonoptimal constant satisfying Eq.~\eqref{eq:CompConnections}. Moreover, from Eq.~\eqref{eq:PoincareIneqProof}, it is clear that if $\phi \in W^{1,2}_{-q}$ and $\nabla \phi = 0$, then $\phi = 0$. Consequently, the denominator in the following quotient is nonzero, and we can define the optimal constant by
    \begin{equation}
        \mathcal{C}_{\mathcal{K}}^2\colonequals \sup_{\substack{\phi \in W^{1,2}_{-q}\\
        \phi \neq 0 }} \frac{C_P^2\|\tilde{\nabla} \phi\|_{L^2}^2}{\| \nabla \phi \|_{L^2}^2}.
    \end{equation}
    The previous estimates show that $\mathcal{C}_{\mathcal{K}}<\infty$ and the optimal constant is defined independently of $R'$.
    \end{proof}

\section{Connection comparison and parallel spinors}
\label{app:proofoflemmaconst}

        \begin{lemma}\label{lemma:BoundConnections2}
                Let $(\Sigma^n, h, \mathcal{K})$ be an asymptotically flat spin initial data set, and let $q=\frac{n-2}{2}$. Suppose that the initial data set does not admit a nonzero $\nabla$-parallel spinor $\psi$ asymptotic to a constant spinor $\psi_0$ at infinity such that $\psi - \psi_0 \in W^{1,2}_{-q}$. Then
            \begin{equation}
            \lambda_{\nabla}\colonequals \inf_{\substack{\psi-\psi_0 \in W^{1,2}_{-q} \\ |\psi_0|=1}}  \int_\Sigma |\nabla \psi|^2 d\mu_h > 0 \quad \text{ and }  \quad  \mathcal{C}^2_{\mathrm{aff}} \colonequals\sup_{\substack{\psi-\psi_0 \in W^{1,2}_{-q}\\ |\psi_0|=1}} \frac{\|\tilde{\nabla} \psi\|^2_{L^2}}{\|\nabla \psi\|^2_{L^2}}  < \infty  \,.
            \end{equation}
        Moreover, $\lambda_\nabla = 0$ if and only if there exists a nonzero $\nabla$-parallel spinor $\psi$. 
        \end{lemma}
        \begin{proof}
        Let $e_1,\ldots, e_n$ be an oriented orthonormal basis obtained after applying the  Gram-Schmidt process  to $\partial_1, \ldots, \partial_n$. Then, as in \Cref{section:spinors}, this frame lifts to a local orthonormal basis $\psi_1,\ldots,\psi_N$ of the spinor bundle with $N=2^{\lfloor{n/2}\rfloor+1}$, where $\lfloor \cdot \rfloor$ is the floor function. Fix a global extension for spinor local orthonormal basis $\psi_1,\ldots,\psi_N$, not necessarily orthonormal frame away from infinity, for any constant spinor $\psi_0$ such that $|\psi_0|=1$ at infinity, we have that
        \begin{equation}\label{eq:const_spin}
            \psi_{0} = \sum_{I=1}^N c^I \psi_I,
        \end{equation}
        where $c^I \in \mathbb{C}$. Observe that $\lambda_\nabla$ is independent of the chosen global extension of $\psi_0$. Indeed, any two such extensions differ by a compactly supported smooth spinor, hence by an element of $W^{1,2}_{-q}$, and therefore define the same minimizing space.

        We proceed by proving that $\lambda_\nabla>0$ by a contradiction argument. Assume $\lambda_\nabla=0$, then there exists a sequence of spinors $\psi_k$ that can be written as $\psi_k = \psi_{0,k} + \xi_k$ where $|\psi_{0,k}|=1$ and $\xi_k \in W^{1,2}_{-q}$ such that
        \begin{equation}
        \|\nabla\psi_k\|_{L^2}= \|\nabla(\psi_{0,k} + \xi_k)\|_{L^2} \longrightarrow 0 \text{ as } k \to \infty.
        \end{equation}
        From \Cref{eq:const_spin}, it is clear that, for a fixed global extension, the space of constant spinors at infinity is finite-dimensional, and its unit-sphere is compact, and, after passing to a subsequence we obtain $\psi_{0,k} \longrightarrow \psi_{0, \infty}$, where $|\psi_{0,\infty}|=1$. Also note that
        \begin{equation}
        \|\nabla(\psi_{0,k} -  \psi_{0,\infty})\|_{L^2} \leq \sum_{I=1}^N |c_k^I-c_\infty^I| \|\nabla \psi_I\|_{L^2} \longrightarrow 0 \quad \text{ as } k \to \infty,
        \end{equation}
        where $c^I_k$ and $c_\infty^I$ are the basis coefficients of $\psi_{0,k}$ and $\psi_{0,\infty}$, respectively, and $\nabla \psi_I \in L^2$ by the asymptotically flatness of $h$. The convergence also yields that $\|\nabla\psi_{0,k}\|_{L^2}$ is uniformly bounded.

        By \Cref{lemma:BoundConnections}, we estimate
        \begin{equation}
        \|\xi_k\|_{W^{1,2}_{-q}}^2  \leq \mathcal{C_K}^2(1+C_P^{-2}) \| \nabla \xi_k\|_{L^2}^2 \leq \mathcal{C_K}^2(1+C_P^{-2}) \left(\| \nabla \psi_{0,k}\|_{L^2} + \| \nabla \psi_k\|_{L^2}\right)^2 ,
        \end{equation}
         which shows that $\xi_k$ is a bounded sequence in $W^{1,2}_{-q}$. Then, there exists a subsequence of $\xi_k$ that converges weakly in $W^{1,2}_{-q}$ to some $\xi_\infty \in W^{1,2}_{-q}$. Since $\nabla: W^{1,2}_{-q} \to L^2$ is bounded, we also have $\nabla \xi_k$ converges weakly in $L^2$ to $\nabla \xi_\infty$. So, we have that
        \begin{equation}
        \nabla(\psi_{0,k} + \xi_k) \rightharpoonup \nabla(\psi_{0,\infty} + \xi_\infty) \text{ in } L^2 \text{ and } \|\nabla(\psi_{0,k} + \xi_k)\|_{L^2} \longrightarrow 0,
        \end{equation}
        and by uniqueness of the limit $\nabla(\psi_{0,\infty} + \xi_\infty)=0$. Since $\psi_\infty \neq 0$, then $\psi_\infty = \psi_{0,\infty} + \xi_\infty$ is a nonzero $\nabla$-parallel spinor, violating the hypothesis. Therefore, we conclude that $\lambda_\nabla>0$.
        
        In what follows, we estimate $\mathcal{C}^2_{\mathrm{aff}}$. Let $\psi = \psi_0 + \xi$, where $|\psi_{0}|=1$ and $\xi \in W^{1,2}_{-q}$, we see that
        \begin{align}
        \|\tilde \nabla \psi \|_{L^2} & \leq \|\tilde \nabla \psi_0 \|_{L^2} + \|\tilde \nabla \xi \|_{L^2} \nonumber \\
        & \leq \|\tilde \nabla \psi_0 \|_{L^2} + \left(\frac{\mathcal{C_K}}{C_P}\right) \|\nabla \xi \|_{L^2} \nonumber \\
        & \leq \|\tilde \nabla \psi_0 \|_{L^2} + \left(\frac{\mathcal{C_K}}{C_P}\right) (\|\nabla \psi \|_{L^2} + \|\nabla \psi_0 \|_{L^2}) \,,
        \end{align}
        where we have used \Cref{lemma:BoundConnections} on the second line. Dividing both sides by $\|\nabla \psi \|_{L^2}$ and using the definition of $\lambda_\nabla$, we obtain
        \begin{align}
        \frac{\|\tilde \nabla \psi \|_{L^2}}{\|\nabla \psi \|_{L^2}} 
        & \leq \left(\frac{\mathcal{C_K}}{C_P}\right) + \frac{1}{\sqrt{\lambda_\nabla}} \left(\|\tilde \nabla \psi_0 \|_{L^2} + \left(\frac{\mathcal{C_K}}{C_P}\right)\|\nabla \psi_0 \|_{L^2} \right).
        \end{align}
        Note that 
        \begin{equation}
        \sup_{|\psi_0|=1}\|\tilde \nabla \psi_0 \|_{L^2}< \infty \text{ and } \sup_{|\psi_0|=1}\|\nabla \psi_0 \|_{L^2}< \infty
        \end{equation}
        since the space of constant spinors $|\psi_0|=1$ is compact and $\nabla$ and $\tilde \nabla$ are continuous maps from the finite-dimensional space  of constant spinors to $L^2$. Therefore, the above estimate is uniformly bounded by above and
        \begin{equation}
        \mathcal{C}^2_{\mathrm{aff}} \colonequals\sup_{\substack{\psi-\psi_0 \in W^{1,2}_{-q}\\ |\psi_0|=1}} \frac{\|\tilde{\nabla} \psi\|^2_{L^2}}{\|\nabla \psi\|^2_{L^2}}  < \infty,
        \end{equation}
        which concludes the proof.

        The remaining claim is that if there exists a nonzero spinor $\psi$ such that $\nabla \psi = 0$, then $\lambda_{\nabla}=0$. To see this, note that from \Cref{eq:connection_spinors} and asymptotic flatness of $h$ and $\mathcal{K}$, we have $\nabla_i = \partial_i + A_i$, where $A_i =O(r^{-1-\tau})$ for $\tau>(n-2)/2$. Thus a $\nabla$-parallel spinor satisfies $\partial_i \psi = -A_i \psi$. Integrating this equation along radial directions as in \cite[Lemma 4.3]{ParkerTaubes1982} shows that $\psi$ is bounded and converges to a nonzero limit along each ray. The limit is the same for every ray, since for each sphere of radius $r$ they differ by order $O(r^{-\tau})$. Let $\psi_0$ be the unique limit along the rays, then we obtain $\psi-\psi_0 = O(r^{-\tau})$ and $\partial(\psi-\psi_0) = O(r^{-1-\tau})$. Since $\tau>q$, it follows that $\psi -\psi_0 \in W^{1,2}_{-q}$ and therefore a normalization of $\psi$ gives an admissible $\nabla$-parallel spinor, proving that $\lambda_{\nabla}=0$.
        \end{proof}

\bibliographystyle{utphyssort}
\bibliography{biblio}

@article{Fewster:2003ey,
    author = "Fewster, Christopher J. and Pfenning, Michael J.",
    title = "{A Quantum weak energy inequality for spin one fields in curved space-time}",
    eprint = "gr-qc/0303106",
    archivePrefix = "arXiv",
    reportNumber = "ESI-1295-2003",
    doi = "10.1063/1.1602554",
    journal = "J. Math. Phys.",
    volume = "44",
    pages = "4480--4513",
    year = "2003"
}

@article{Dawson:2006py,
    author = "Dawson, S. P. and Fewster, Christopher J.",
    title = "{An Explicit quantum weak energy inequality for Dirac fields in curved spacetimes}",
    eprint = "gr-qc/0604106",
    archivePrefix = "arXiv",
    doi = "10.1088/0264-9381/23/23/005",
    journal = "Class. Quant. Grav.",
    volume = "23",
    pages = "6659--6681",
    year = "2006"
}

@article{Freivogel:2020hiz,
    author = "Freivogel, Ben and Kontou, Eleni-Alexandra and Krommydas, Dimitrios",
    title = "{The Return of the Singularities: Applications of the Smeared Null Energy Condition}",
    eprint = "2012.11569",
    archivePrefix = "arXiv",
    primaryClass = "gr-qc",
    doi = "10.21468/SciPostPhys.13.1.001",
    journal = "SciPost Phys.",
    volume = "13",
    number = "1",
    pages = "001",
    year = "2022"
}

@article{Fewster:2021mmz,
    author = "Fewster, Christopher J. and Kontou, Eleni-Alexandra",
    title = "{A semiclassical singularity theorem}",
    eprint = "2108.12668",
    archivePrefix = "arXiv",
    primaryClass = "gr-qc",
    doi = "10.1088/1361-6382/ac566b",
    journal = "Class. Quant. Grav.",
    volume = "39",
    number = "7",
    pages = "075028",
    year = "2022"
}

@article{Fewster:2018ltq,
    author = "Fewster, Christopher J.",
    editor = "Crispino, L. C. B. and Dolan, S. R. and Fewster, C. J. and Matsas, G. E. A. and Vanzella, D. A. T.",
    title = "{The art of the state}",
    eprint = "1803.06836",
    archivePrefix = "arXiv",
    primaryClass = "gr-qc",
    doi = "10.1142/S0218271818430071",
    journal = "Int. J. Mod. Phys. D",
    volume = "27",
    number = "11",
    pages = "1843007",
    year = "2018"
}

@article{Hollands:2004yh,
    author = "Hollands, Stefan and Wald, Robert M.",
    title = "{Conservation of the stress tensor in interacting quantum field theory in curved spacetimes}",
    eprint = "gr-qc/0404074",
    archivePrefix = "arXiv",
    doi = "10.1142/S0129055X05002340",
    journal = "Rev. Math. Phys.",
    volume = "17",
    pages = "227--312",
    year = "2005"
}

@inbook{Khavkine:2014mta,
    author = "Khavkine, Igor and Moretti, Valter",
    editor = "Brunetti, Romeo and Dappiaggi, Claudio and Fredenhagen, Klaus and Yngvason, Jakob",
    title = "{Algebraic QFT in Curved Spacetime and quasifree Hadamard states: an introduction}",
    booktitle = "{Advances in Algebraic Quantum Field Theory}",
    eprint = "1412.5945",
    archivePrefix = "arXiv",
    primaryClass = "math-ph",
    doi = "10.1007/978-3-319-21353-8_5",
    pages = "191--251",
    month = "12",
    year = "2014"
}

@article{Faraoni:1998qx,
    author = "Faraoni, Valerio and Gunzig, Edgard and Nardone, Pasquale",
    title = "{Conformal transformations in classical gravitational theories and in cosmology}",
    eprint = "gr-qc/9811047",
    archivePrefix = "arXiv",
    reportNumber = "IUCAA-24-98",
    journal = "Fund. Cosmic Phys.",
    volume = "20",
    pages = "121",
    year = "1999"
}

@article{Barcelo:1999hq,
    author = "Barcelo, Carlos and Visser, Matt",
    title = "{Traversable wormholes from massless conformally coupled scalar fields}",
    eprint = "gr-qc/9908029",
    archivePrefix = "arXiv",
    doi = "10.1016/S0370-2693(99)01117-X",
    journal = "Phys. Lett. B",
    volume = "466",
    pages = "127--134",
    year = "1999"
}

@book{Misner:1973prb,
    author = "Misner, Charles W. and Thorne, K. S. and Wheeler, J. A.",
    title = "{Gravitation}",
    isbn = "978-0-7167-0344-0, 978-0-691-17779-3",
    publisher = "W. H. Freeman",
    address = "San Francisco",
    year = "1973"
}

@article{Graf:2022mko,
    author = "Graf, Melanie and Kontou, Eleni-Alexandra and Ohanyan, Argam and Schinnerl, Benedict",
    title = "{Hawking-Type Singularity Theorems for Worldvolume Energy Inequalities}",
    eprint = "2209.04347",
    archivePrefix = "arXiv",
    primaryClass = "gr-qc",
    doi = "10.1007/s00023-024-01502-6",
    journal = "Annales Henri Poincare",
    volume = "26",
    number = "11",
    pages = "3871--3906",
    year = "2025"
}

@article{Leibovitz:1970ar,
    author = "Leibovitz, Clement and Israel, W.",
    title = "{Maximum Efficiency of Energy Release in Spherical Collapse}",
    doi = "10.1103/PhysRevD.1.3226",
    journal = "Phys. Rev. D",
    volume = "1",
    pages = "3226--3228",
    year = "1970"
}

@article{Witten1981,
  author  = {Witten, Edward},
  title   = {A Simple Proof of the Positive Energy Theorem},
  journal = {Communications in Mathematical Physics},
  volume  = {80},
  number  = {3},
  pages   = {381--402},
  year    = {1981},
  doi     = {10.1007/BF01208277}
}

@article{Schoen:1979rg,
    author = "Schoen, R. and Yau, Shing-Tung",
    title = "{On the Proof of the positive mass conjecture in general relativity}",
    doi = "10.1007/BF01940959",
    journal = "Commun. Math. Phys.",
    volume = "65",
    pages = "45--76",
    year = "1979"
}

@article{Fliss:2023rzi,
    author = "Fliss, Jackson R. and Freivogel, Ben and Kontou, Eleni-Alexandra and Santos, Diego Pardo",
    title = "{Non-minimal coupling, negative null energy, and effective field theory}",
    eprint = "2309.10848",
    archivePrefix = "arXiv",
    primaryClass = "hep-th",
    doi = "10.21468/SciPostPhys.16.5.119",
    journal = "SciPost Phys.",
    volume = "16",
    number = "5",
    pages = "119",
    year = "2024"
}

@article{Fewster:2007rh,
    author = "Fewster, Christopher J. and Smith, Calvin J.",
    title = "{Absolute quantum energy inequalities in curved spacetime}",
    eprint = "gr-qc/0702056",
    archivePrefix = "arXiv",
    doi = "10.1007/s00023-008-0361-0",
    journal = "Annales Henri Poincare",
    volume = "9",
    pages = "425--455",
    year = "2008"
}

@article{Fewster:2018pey,
    author = "Fewster, Christopher J. and Kontou, Eleni-Alexandra",
    title = "{Quantum strong energy inequalities}",
    eprint = "1809.05047",
    archivePrefix = "arXiv",
    primaryClass = "gr-qc",
    doi = "10.1103/PhysRevD.99.045001",
    journal = "Phys. Rev. D",
    volume = "99",
    number = "4",
    pages = "045001",
    year = "2019"
}

@article{Fewster:2007ec,
    author = "Fewster, Christopher J. and Osterbrink, Lutz W.",
    title = "{Quantum Energy Inequalities for the Non-Minimally Coupled Scalar Field}",
    eprint = "0708.2450",
    archivePrefix = "arXiv",
    primaryClass = "gr-qc",
    doi = "10.1088/1751-8113/41/2/025402",
    journal = "J. Phys. A",
    volume = "41",
    pages = "025402",
    year = "2008"
}

@article{Ford:1994bj,
    author = "Ford, L. H. and Roman, Thomas A.",
    title = "{Averaged energy conditions and quantum inequalities}",
    eprint = "gr-qc/9410043",
    archivePrefix = "arXiv",
    reportNumber = "TUTP-94-16",
    doi = "10.1103/PhysRevD.51.4277",
    journal = "Phys. Rev. D",
    volume = "51",
    pages = "4277--4286",
    year = "1995"
}

@article{Fewster:1998pu,
    author = "Fewster, Christopher J. and Eveson, S. P.",
    title = "{Bounds on negative energy densities in flat space-time}",
    eprint = "gr-qc/9805024",
    archivePrefix = "arXiv",
    doi = "10.1103/PhysRevD.58.084010",
    journal = "Phys. Rev. D",
    volume = "58",
    pages = "084010",
    year = "1998"
}

@article{Fewster:2002ne,
    author = "Fewster, Christopher J. and Roman, Thomas A.",
    title = "{Null energy conditions in quantum field theory}",
    eprint = "gr-qc/0209036",
    archivePrefix = "arXiv",
    doi = "10.1103/PhysRevD.67.044003",
    journal = "Phys. Rev. D",
    volume = "67",
    pages = "044003",
    year = "2003",
    note = "[Erratum: Phys.Rev.D 80, 069903 (2009)]"
}

@article{Hafemann:2025mjf,
    author = "Hafemann, Eduardo and Kontou, Eleni-Alexandra",
    title = "{Penrose inequality for integral energy conditions}",
    eprint = "2504.19794",
    archivePrefix = "arXiv",
    primaryClass = "gr-qc",
    doi = "10.1088/1361-6382/ae0405",
    journal = "Class. Quant. Grav.",
    volume = "42",
    number = "19",
    pages = "195016",
    year = "2025"
}

@article{Kontou:2023ntd,
    author = "Kontou, Eleni-Alexandra and Sacchi, Veronica",
    title = "{A generalization of the Hawking black hole area theorem}",
    eprint = "2303.06788",
    archivePrefix = "arXiv",
    primaryClass = "gr-qc",
    doi = "10.1007/s10714-024-03245-5",
    journal = "Gen. Rel. Grav.",
    volume = "56",
    number = "5",
    pages = "62",
    year = "2024"
}

@article{Fewster:2019bjg,
    author = "Fewster, Christopher J. and Kontou, Eleni-Alexandra",
    title = "{A new derivation of singularity theorems with weakened energy hypotheses}",
    eprint = "1907.13604",
    archivePrefix = "arXiv",
    primaryClass = "gr-qc",
    doi = "10.1088/1361-6382/ab685b",
    journal = "Class. Quant. Grav.",
    volume = "37",
    number = "6",
    pages = "065010",
    year = "2020"
}

@article{Ford:1978qya,
    author = "Ford, L. H.",
    title = "{Quantum Coherence Effects and the Second Law of Thermodynamics}",
    doi = "10.1098/rspa.1978.0197",
    journal = "Proc. Roy. Soc. Lond. A",
    volume = "364",
    pages = "227--236",
    year = "1978"
}

@article{Epstein:1965zza,
    author = "Epstein, H. and Glaser, V. and Jaffe, A.",
    title = "{Nonpositivity of energy density in Quantized field theories}",
    doi = "10.1007/BF02749799",
    journal = "Nuovo Cim.",
    volume = "36",
    pages = "1016",
    year = "1965"
}

@article{Earman:2014nra,
    author = "Earman, John",
    title = "{No superluminal propagation for classical relativistic and relativistic quantum fields}",
    doi = "10.1016/j.shpsb.2014.07.005",
    journal = "Stud. Hist. Phil. Sci. B",
    volume = "48",
    pages = "102--108",
    year = "2014"
}

@article{Kontou:2020bta,
    author = "Kontou, Eleni-Alexandra and Sanders, Ko",
    title = "{Energy conditions in general relativity and quantum field theory}",
    eprint = "2003.01815",
    archivePrefix = "arXiv",
    primaryClass = "gr-qc",
    doi = "10.1088/1361-6382/ab8fcf",
    journal = "Class. Quant. Grav.",
    volume = "37",
    number = "19",
    pages = "193001",
    year = "2020"
}

@article{Kontou:2014tha,
    author = "Kontou, Eleni-Alexandra and Olum, Ken D.",
    title = "{Quantum inequality in spacetimes with small curvature}",
    eprint = "1410.0665",
    archivePrefix = "arXiv",
    primaryClass = "gr-qc",
    doi = "10.1103/PhysRevD.91.104005",
    journal = "Phys. Rev. D",
    volume = "91",
    number = "10",
    pages = "104005",
    year = "2015"
}

@article{jang1976positive,
  title={On the positive energy conjecture},
  author={Jang, Pong Soo},
  journal={Journal of Mathematical Physics},
  volume={17},
  number={1},
  pages={141--145},
  year={1976},
  publisher={AIP Publishing}
}

@article{OMurchadha:1974pq,
    author = "O Murchadha, Niall and York, James W.",
    title = "{Gravitational energy}",
    doi = "10.1103/PhysRevD.10.2345",
    journal = "Phys. Rev. D",
    volume = "10",
    pages = "2345--2357",
    year = "1974"
}

@book{GeometricRelativity,
  author    = {Dan A. Lee},
  title     = {Geometric Relativity},
  series    = {Graduate Studies in Mathematics},
  volume    = {201},
  publisher = {American Mathematical Society},
  year      = {2019},
  address   = {Providence, RI},
  isbn      = {978-1-4704-5081-6}
}

@misc{GeometricRelativityErratum,
  author    = {Dan A. Lee},
  title     = {Errata for Geometric Relativity by Dan A. Lee, as of March 8, 2024.},
  publisher = {American Mathematical Society},
  year      = {2024},
  url   = {https://www.ams.org/publications/authors/books/submit-book/gsm-201-errata.pdf},
  note      = {Version of March 8, 2024. Accessed October 19, 2026}
}

@article{Bartnik,
  title={The mass of an asymptotically flat manifold},
  author={Robert Bartnik},
  journal={Communications on Pure and Applied Mathematics},
  doi = "10.1002/cpa.3160390505",
  year={1986},
  volume={39},
  pages={661-693},
}

@article{Gibbons,
    author = "Gibbons, G. W. and Hawking, S. W. and Horowitz, Gary T. and Perry, Malcolm J.",
    title = "{Positive Mass Theorems for Black Holes}",
    reportNumber = "Print-82-0505 (PRINCETON)",
    doi = "10.1007/BF01213209",
    journal = "Commun. Math. Phys.",
    volume = "88",
    pages = "295",
    year = "1983"
}

@article{ParkerTaubes1982,
  author  = {Thomas H. Parker and Clifford H. Taubes},
  title   = {On Witten's Proof of the Positive Energy Theorem},
  journal = {Communications in Mathematical Physics},
  volume  = {84},
  number  = {2},
  pages   = {223--238},
  year    = {1982},
}

@Inbook{Chrusciel1986,
author="Chru{\'{s}}ciel, Piotr",
editor="Bergmann, Peter G.
and De Sabbata, Venzo",
title="Boundary Conditions at Spatial Infinity",
bookTitle="Topological Properties and Global Structure of Space-Time",
year="1986",
publisher="Springer US",
doi="10.1007/978-1-4899-3626-4_5",
address="Boston, MA",
pages="49--59",
}

@article{Arnowitt:1960es,
    author = "Arnowitt, Richard L. and Deser, Stanley and Misner, Charles W.",
    title = "{Canonical variables for general relativity}",
    doi = "10.1103/PhysRev.117.1595",
    journal = "Phys. Rev.",
    volume = "117",
    pages = "1595--1602",
    year = "1960"
}

@article{BeigChrusciel:1996,
    author = {Beig, Robert and Chruściel, Piotr T.},
    title = {Killing vectors in asymptotically flat space–times. {I}. {A}symptotically translational {K}illing vectors and the rigid positive energy theorem},
    journal = {J. Math. Phys.},
    volume = {37},
    pages = {1939-1961},
    year = {1996},
    doi = {10.1063/1.531497},
}

@article{ChruscielMaerten:2006,
    author = {Chruściel, Piotr T. and Maerten, Daniel},
    title = {Killing vectors in asymptotically flat space-times. {II}. {A}symptotically translational {K}illing vectors and the rigid positive energy theorem in higher dimensions},
    journal = {J. Math. Phys.},
    volume = {47},
    number = {2},
    pages = {022502},
    year = {2006},
    doi = {10.1063/1.2167809},
}

@article{Huang:2019lnr,
    author = "Huang, Lan-Hsuan and Lee, Dan A.",
    title = "{Equality in the Spacetime Positive Mass Theorem}",
    doi = "10.1007/s00220-019-03619-w",
    journal = "Commun. Math. Phys.",
    volume = "376",
    number = "3",
    pages = "2379--2407",
    year = "2020"
}

@misc{HirschHuang:2025,
      title={Monotonicity of Causal {K}illing Vectors and Geometry of {ADM} Mass Minimizers}, 
      author={Sven Hirsch and Lan-Hsuan Huang},
      year={2025},
      eprint={2510.10306},
      archivePrefix={arXiv},
      primaryClass={gr-qc},
      url={https://arxiv.org/abs/2510.10306}, 
}

@book{LawsonMichelsohn1989,
  title     = {Spin Geometry},
  author    = {Lawson, H. Blaine and Michelsohn, Marie-Louise},
  series    = {Princeton Mathematical Series},
  volume    = {38},
  year      = {1989},
  publisher = {Princeton University Press},
  address   = {Princeton, N.J.},
  isbn      = {978-0-691-08542-5}
}

\end{document}